\documentclass[11pt,a4paper]{article}
\usepackage[T1]{fontenc}
\usepackage[utf8]{inputenc}
\usepackage[margin=0.95in,top=0.85in,bottom=0.85in]{geometry}
\usepackage{amsmath,amssymb,mathtools}
\usepackage{fourier}
\usepackage{amsthm}
\usepackage{microtype}
\usepackage{graphicx}
\usepackage[dvipsnames]{xcolor}
\usepackage[hyphens]{url}
\usepackage[authoryear,round]{natbib}
\let\cite\citep
\setcitestyle{aysep={}}
\usepackage{booktabs,array,arydshln,multirow}
\usepackage{caption,subcaption}
\usepackage{enumitem}
\usepackage{nicefrac,xspace,etoolbox}
\usepackage{tikz,pgffor,relsize,dsfont}
\usetikzlibrary{patterns,backgrounds,calc,shapes,decorations,matrix,arrows,fit}
\usepackage{algorithm,algorithmic,listings,newfloat}
\usepackage{float,multicol,verbatim,textcomp,eurosym}
\usepackage{thmtools}
\usepackage[disable]{todonotes}
\usepackage{pifont}
\usepackage{placeins}
\usepackage{titlesec,setspace,tocloft}
\definecolor{winered}{rgb}{0.5,0.1,0.1}
\definecolor{darkgreen}{rgb}{0,0.35,0}
\definecolor{myblue}{rgb}{0,0,0.6}
\definecolor{myred}{rgb}{0.6,0,0}
\usepackage[colorlinks=true,linkcolor=winered,citecolor=darkgreen,urlcolor=blue,pdfusetitle,hypertexnames=false]{hyperref}
\usepackage[sort&compress,nameinlink]{cleveref}
\allowdisplaybreaks[2]
\titleformat{\section}{\normalfont\Large\bfseries}{\thesection.}{0.6em}{}
\titleformat{\subsection}{\normalfont\large\bfseries}{\thesubsection.}{0.6em}{}
\newcommand{\paperfigure}[2][\linewidth]{%
  \IfFileExists{#2}{\includegraphics[width=#1,keepaspectratio]{#2}}{%
    \begingroup\setlength{\fboxsep}{5pt}%
    \fbox{\parbox[c][3cm][c]{\dimexpr#1-2\fboxsep-2\fboxrule\relax}{%
      \centering\small\textbf{Original figure not supplied}\par\medskip
      \footnotesize\nolinkurl{#2}}}\endgroup}%
}

\newcommand{\best}{\operatorname{best}}

\theoremstyle{definition}
\newtheorem{definition}{Definition}[section]

\theoremstyle{plain}
\newtheorem{theorem}{Theorem}[section]

\newtheorem{proposition}[theorem]{Proposition}
\newtheorem{observation}{Observation}[section]
\newtheorem{lemma}[observation]{Lemma}

\newtheorem{example}{Example}[section]

\tikzset{fontscale/.style={font=\relsize{#1}}}

\newcommand{\p}{{{\mathrm{P}}}}

\newcommand{\conp}{{{\mathrm{coNP}}}}

\newcommand{\basicAV}{\mbox{BasicAV}}
\newcommand{\costAV}{AV/Cost}
\newcommand{\Phragmen}{Phragm\'en}

\newcommand{\MesApr}{{MES\text{-}Appr}}
\newcommand{\MesCost}{\ensuremath{\text{{MES\text{-}Cost}}}}

\newcommand{\budget}{\ensuremath{B}}
\newcommand{\cost}{\ensuremath{\mathrm{cost}}}

\DeclareRobustCommand{\abbrevcrefs}{%
  \Crefname{theorem}{Thm.}{Thms.}%
  \Crefname{example}{Ex.}{Exs.}%
  \Crefname{proposition}{Pr.}{Prs.}%
  \Crefname{corollary}{Cor.}{Cors.}%
}
\date{}
\DeclareRobustCommand{\Shcref}[1]{{\abbrevcrefs\Cref{#1}}}
\usepackage{pifont}

\newif\ifhideproofs

\ifhideproofs
  \usepackage{environ}
  \NewEnviron{hide}{}

\fi

\makeatletter

\providecommand{\solutionname}{Proof}
\makeatother

\title{Strategic Merging of Project Proposals in Participatory Budgeting}
\author{%
  Piotr Faliszewski, \textit{\small AGH University of Science and Technology}\\
  Łukasz Janeczko, \textit{\small AGH University of Science and Technology}\\
  Grzegorz Lisowski, \textit{\small University of Groningen}\\
  Grzegorz Pierczyński, \textit{\small University of Warsaw}\\
  Zein Pishbin, \textit{\small University of Amsterdam}%
}
\hypersetup{pdfauthor={Piotr Faliszewski, Łukasz Janeczko, Grzegorz Lisowski, Grzegorz Pierczyński, Zein Pishbin}}
\date{}
\makeatletter
\renewcommand{\@maketitle}{%
  \newpage\null\vspace{-1.2em}%
  {\raggedright\LARGE\bfseries\@title\par}%
  \vskip 1em
  {\raggedright\large\@author\par}%
  \vskip 1.3em
}
\makeatother

\begin{document}

\maketitle 

\begin{abstract}
In approval-based participatory budgeting (PB), project proposers may strategically merge their proposals into bundles, thereby affecting both which projects are selected and how the resulting outcomes perform in terms of welfare and fairness. We investigate this behavior, focusing on how different voting rules shape proposers' incentives to form coalitions. In particular, we ask when an election in which all projects remain separate admits no profitable merges. Also, we establish the computational complexity of checking whether an election is stable. Finally, using real-world PB data, we examine the impact of strategic merging on voters' welfare.
\end{abstract}

\medskip
\noindent\rule{\textwidth}{0.8pt}
\begingroup
\renewcommand{\contentsname}{\makebox[\textwidth][c]{Contents}}
\begin{spacing}{0.95}
\tableofcontents
\end{spacing}
\endgroup
\noindent\rule{\textwidth}{0.5pt}
\clearpage

\section{Introduction}

Participatory budgeting is a process where members of a given
society---typically people living in some city or under another local
jurisdiction---vote on which projects to implement, among those that
they submitted for consideration. Each project has some cost and the
local government provides some budget to spend. The goal of
participatory budgeting is to let people decide what is truly
important for them, but also to educate them about the intricacies of
preparing public projects and analyzing their costs. Yet, as in many
cases where money is involved, such beautiful ideas sometimes get
corrupted. For example, consider the Polish municipality of
Wieliczka. The results of their two PB elections (for
municipality-wide projects), for the years 2022 and 2023, include the
following two projects (the same in both years, except for minor
changes in costs and that the first one also includes Janowice village
in~2023)\footnote{See \url{https://www.wieliczka.eu/pl/201129/28695/wyniki-wielickiego-budzetu-obywatelskiego.html} for the election results.}:
\begin{enumerate}
\item Safety upgrade in the villages of Mietni\'ow, Pawlikowice,
  Choragwica, Graj\'ow, Dobranowice, Jank\'owka, Raciborsko, Lednica
  G\'orna, Podstolice, Gorzk\'ow, Janowice.
\item Improvements in the villages of Brzegi, \ Byszyce,  \ Czarnochowice,
Grabie, \ Kokot\'ow, \  Ma\l{}a Wie\'s, Strumiany, \  Su\l{}k\'ow, \ \'{S}ledziejowice, Wegrzce Wielkie, Zabawa.
\end{enumerate}
These projects do not appear to be submitted by members of the general
public, but rather look like the effect of coordination and merging of
ideas provided by the heads of the respective villages. Although this
may help these villages supplement their local budgets, it also blurs
the usual PB ideal of many specific, independently proposed projects
being evaluated directly by the public.

Our main goal is to analyze the possibility and consequences of
project merging in PB elections. To this end, we define coalitional
games where projects are the players and coalitions represent merged
proposals. A coalition is successful if the joint project that it
represents gets funded; we focus on deviations by proposers of projects
that are not funded under the current structure. So, a deviation is a
way to turn previously unfunded projects into funded ones. In our
analysis, we focus on the classic greedy approval rule (which we call
\basicAV{}) and on the Method of Equal Shares (MES), but occasionally we
also consider other rules.

We ask the following three questions: (1) Under which rules is the
existence of stable coalitions guaranteed? (2)~When is the coalition
of singletons stable and how computationally challenging is
recognizing such situations? (3)~How does forming stable coalitions
affect voter-oriented outcome measures (including cost-based welfare, Chamberlin--Courant
coverage, and Nash welfare)? Our analysis addresses both theoretical aspects and
experiments on real-life data.

Intuitively, the voting rule used in a PB election should have a strong
impact on proposers' incentives to merge projects. Indeed, one reason
why merging is so ubiquitous in Wieliczka's PB is that---like many other
municipalities---it uses the classic greedy rule: This rule considers
projects from the most to the least supported one, funding each that
fits into the remaining budget at the time of its consideration. Under
this rule, merging can be beneficial as increased support may
outweigh the risk of not fitting into the budget (especially as this
risk can often be predicted from past experience).

So would Wieliczka get different results if it used a different rule?
We cannot say for sure, but when in 2023 it applied MES in its
experimental ecology-oriented ``Green Million'' PB, the results were
very different:\footnote{See \url{https://zb.wieliczka.eu/budzet-obywatelski}.} 64 projects were submitted, of which 30 were funded,
none of which appeared to be a result of merging.\footnote{This
  comparison to their usual PB elections is not fully adequate, as in the
  ``Green Million'' one could not submit a project with a cost higher
  than 10\% of the total budget, whereas in regular PB elections in
  Wieliczka the limit is 50\%. Still, if proposers acted as usual, we
  would have seen only 10 projects funded, not 30.} For example,
  the following three projects were among the funded ones:
\begin{enumerate}
\item Purchase of ten phototraps against littering.
\item Breeding boxes for the common swifts.
\item Arranging the slope by the Gorzk\'ow Primary School.
\end{enumerate}
They are much more specific than the ones submitted in their usual PB
elections. One might think that this is simply because MES is a
proportional rule, and so merging is not beneficial. Our results show
that the situation is more subtle:

\begin{quote}
\emph{Under both \basicAV{} and MES, merging can be
  beneficial and the coalition of singletons need not be stable. Yet,
  experiments show that singleton coalitions are far more often stable
  under MES and, overall, MES appears substantially less
sensitive to merging than \basicAV{}, both in terms of changes in
cost-based welfare and in terms of equality among voters. 
  }
\end{quote}

Interestingly, there are also proportional rules, such as \Phragmen{} or
MES with approval utilities, as well as nonproportional ones, such as
AV/Cost, under which merging is never beneficial. In particular, this
pinpoints a strong difference between the two variants of the Method of
Equal Shares. This is in line with the results of
\citet{faliszewski2024strategic}, who found that these two variants
incentivize proposers to price their projects at different levels.

\paragraph{Related Work.}
Our work is closely related to several lines of research. First,
\emph{coalition formation} has been of crucial importance
\cite{von1947theory}. Within social choice theory, one area concerned
with forming coalitions focuses on \emph{hedonic games}, introduced by
\citet{dreze1980hedonic}. There, the task of the designer is to
partition the agents into coalitions in such a way as to ensure the
stability of the proposed partition (assuming that the agents have
preferences over what groups they belong to). This problem has been
extensively studied from the perspective of computational complexity,
including problems such as checking the existence of core-stable
partitions \cite{ballester2004np} or Nash-stable ones
\cite{gairing2010computing}. See the work of \citet{Aziz_Savani_2016}
for an overview of research on hedonic games.

\citet{faliszewski2024strategic}~recently studied strategic behavior of
project proposers in participatory budgeting from the perspective of
strategic cost selection. Moreover, \citet{faliszewski2025project}~investigated
how project proposers with several potential proposals can
strategically choose which of them to put forward. In both of
those contributions, contrary to the scenario we consider here, project
proposers act non-cooperatively. Interactions between projects in PB have also been studied by~\citet{jain2020interactions}.

Another line of research that is closely related to the game-theoretic
approach to participatory budgeting is \emph{strategic candidacy},
initiated by \citet{dutta2001strategic}; see also, e.g.,
\cite{eraslan2004strategic,rodriguez2006candidate,rodriguez2006correspondence,lang2013new,polukarov2015convergence,brill2015strategic}.
There, candidates taking part in an election can choose to abstain in
order to improve the election outcome for themselves. This is similar in spirit to coalition formation among candidates, as in strategic candidacy candidates also 
act strategically to influence the outcome in their~favor.

Finally, questions of stability under strategic grouping have also been
studied in related allocation settings; e.g., \citet{young_balinski_stability} study stability and coalition-like phenomena in apportionment systems.

\section{Preliminaries}

A \emph{(participatory budgeting) election} is a
tuple~$E=(P,V, \budget)$, where~$P = \{p_1, \dots, p_m \}$ is a set of
\emph{projects},~$V= \{v_1, \dots, v_n \}$ is a set of \emph{voters},
and~$\budget \in \mathbb{R}_+$ is a \emph{budget}.  Further, each
project~$p \in P$ has its associated positive \emph{cost} that does
not exceed the budget, i.e.,~$0 < \cost(p) \leq \budget$.  For a set
of projects~$W \subseteq P$, we say that it is \emph{feasible} if its
total cost does not exceed the budget,
i.e.,~$\sum_{p \in W} \cost(p) \leq \budget$; it is
\emph{exhaustive} if neither of its proper supersets is feasible.
Each voter~$v \in V$ has a set $A(v) \subseteq P$ of projects that~$v$
\emph{approves}.  For a project~$p \in P$, we let
$S(p)=\{v\in V \mid p\in A(v)\}$ be the set of its supporters (and we
assume it to be nonempty).

\paragraph{PB Voting Rules.}

A \emph{(voting) rule} is a function~$f$ that, given an election $E$, selects a feasible set of projects (an \emph{outcome}) for this election.
Below we define the rules that we focus on.
All of them start with an empty outcome~$W$ and proceed sequentially, at each step adding a new project to~$W$.
Some of the rules require tie-breaking to make them resolute; in such cases we assume a fixed lexicographic tie-breaking order~$\succ$.

\begin{description}
\item[{\basicAV{}}.]
At each step, a project~$p$ with $\cost(p) \leq \budget -\cost(W)$ maximizing~$|S(p)|$ is chosen, until~$W$ is exhaustive (or no remaining project fits in the budget).

\item[{\costAV{}}.]
At each step, a project~$p$ with $\cost(p)\leq \budget-\cost(W)$ maximizing $\nicefrac{|S(p)|}{\cost(p)}$ is chosen until~$W$ is exhaustive (or no remaining project fits the budget).
This rule is also known as \emph{greedy approval-per-cost voting}.

\item[{\Phragmen{}}.]  Each voter~$v$ has personal funds~$b_v$,
  initially equal to~$0$.  Voters receive virtual money continuously,
  at a constant rate.  When for some project~$p$ it holds
  that~$\sum_{v\in S(p)} b_v = \cost(p)$ and
  $\cost(p) \leq \budget-\cost(W)$, $p$ is chosen and supporters'
  funds are reset ($b_v$ is set to 0 for each~$v\in S(p)$). This
  continues until~$W$ is exhaustive (or no remaining project fits in
  the budget). See the works of
  \citet{bri-fre-jan-lac:c:phragmen,los-chr-gro:c:phragmen-pb}.

\item[{\MesCost{}}.]  Each voter~$v$ is given an
  endowment~$b_v \in \mathbb{R}_+$ that initially
  equals~$\nicefrac{\budget}{n}$.  A project~$p$ is
  called~\emph{$\rho$-affordable} if its cost can be covered by its
  supporters so that none of them pays more than~$\rho \cdot \cost(p)$
  units, i.e.,
  \[
  \textstyle \sum_{v\in S(p)} \min(b_v, \rho \cdot \cost(p)) =
  \cost(p).
  \] At each step, among all affordable projects the rule
  selects one with minimum~$\rho$ (ties are broken by~$\succ$). Then,
  it updates endowments with $b_v$ set to
  $\max(0, b_v-\rho \cdot \cost(p))$ for each~$v\in S(p)$.  This
  continues until there are no affordable projects left.

\item[{\MesApr{}.}] This rule is identical to \MesCost{} except that project $p$ is~$\rho$-affordable if:
\[
\textstyle \sum_{v\in S(p)} \min(b_v, \rho) = \cost(p).
\]
\end{description}
MES family of rules was introduced by \citet{peters2020proportionality}
and \citet{pet-pie-sko:c:pb-mes}.

\paragraph{Structured Domains.}
We are sometimes interested in restricted---but still
meaningful---classes of elections. For example, in \emph{plurality
  profiles} a voter can only select one project to approve and,
indeed, some cities enforce this
constraint~\citep{faliszewski2023participatory}.  Then, in
\emph{party list} profiles the projects are grouped into parties and
voters approve all members of one such group.  Laminar preferences
provide further stratification of party-list ones (see the definition
below). Note that our notion of laminarity is different from that of
\citet{peters2020proportionality}, but is also sometimes used in the
literature~\citep{faliszewski2025project}. 


\begin{definition}
  Fix an election $E=(P,V,\budget)$.  We say that voters' preferences
  form a \emph{plurality profile} if, for every voter $v$,
  $|A(v)| =1$. Furthermore, they are a \emph{party list profile} if,
  for every pair of voters $v$ and $v'$, either $A(v) = A(v')$ or
  $A(v) \cap A(v') = \emptyset$. Finally, voters form a \emph{laminar
    profile} if, for each pair of voters $v$ and $v'$, either (1)
  $A(v) \subseteq A(v')$, (2) $A(v') \subseteq A(v)$, or (3)
  $A(v) \cap A(v') = \emptyset$.
\end{definition}

\section{The Model of Coalitional Elections}

For an election~$(P,V,\budget)$, we assume that each proposer has exactly one project to submit.
Then, we consider the possibility that proposers merge their projects into \emph{coalitions}, which then compete as single proposals.

\paragraph{Compatibility Graph.}
Not all sets of projects can be merged into a coherent proposal. Indeed, it is hard to imagine completely unrelated endeavors being developed as a single project.
To model such feasibility constraints, we introduce a \emph{compatibility graph} $G=(P, \mathcal{R})$ whose vertices are projects and edges represent pairwise compatibility.
We require that each coalition forms a connected subgraph within~$G$.

This assumption is deliberately simple and ensures that feasibility constraints can be checked efficiently; later, we discuss that stricter notions 
may better capture tight compatibility in practice.

\paragraph{Coalitional Elections.}
Consider an election $E=(P,V,\budget)$, a
partition~$\mathcal{P}= \{\mathcal{P}_1, \dots, \mathcal{P}_{\ell}\}$
of~$P$ into coalitions, and a compatibility graph $G$. By a slight
abuse of notation, we let $E_\mathcal{P} = (\mathcal{P},V,\budget)$ be
the \emph{coalitional election} for this partition, where every coalition is
a proposal; for
every~$\mathcal{P}_i \in \mathcal{P}$ we let
$\cost(\mathcal{P}_i) = \sum_{p \in \mathcal{P}_i} \cost(p)$, and we
set $S(\mathcal{P}_i) = \bigcup_{p\in \mathcal{P}_i} S(p)$; i.e., a
voter supports a coalition if they support at least one of its
members. This captures a simple ``bundling'' effect, but may
overestimate support when voters are cost-sensitive.  Further, for
each $\mathcal{P}_i$ we require that its projects form a connected
subgraph of~$G$. As for all elections, we require that the cost of
each coalition (here understood as a project) is at most $\budget$.



By~$\mathcal{P}(p)$ we denote the coalition from~$\mathcal{P}$ that
contains project~$p$.
If a voting rule $f$ selects coalition $\mathcal{P}(p)$, then we say that
project~$p$ is \emph{satisfied} in~$E_{\mathcal{P}}$ under this rule.
We assume that the tie-breaking order in~$E_{\mathcal{P}}$ follows the
ordering of the best project in each coalition with respect
to~$\succ$.

\paragraph{Independent Coalitional Election.}
We will often consider the special case where each project competes on
its own, i.e., where each project~$p \in P$ forms a singleton
coalition~$\{p\}$.  We call this the \emph{independent coalitional
  election} (ICE).

\begin{definition}
  A coalitional election~$E_{\mathcal{P}}$ is
  \emph{independent} if, for each coalition~$\mathcal{P}_i \in \mathcal{P}$,~$|\mathcal{P}_i|=1$.
\end{definition}

\paragraph{Stable Coalitional Elections.}
Take a coalitional
election~$E_{\mathcal{P}}= (\mathcal{P}, V, \budget)$ and a set of
\emph{deviating} projects~$D \subseteq P$.  A coalitional
election~$E_{\mathcal{P}'}= (\mathcal{P}', V, \budget)$ is a deviation
by~$D$ if the projects in~$D$ form one connected coalition
in~$\mathcal{P}'$ and, for every pair of projects~$p, p' \notin D$,
the two projects belong to the same coalition in~$\mathcal{P}'$ if and
only if they belonged to the same coalition in~$\mathcal{P}$. So, the
partition remains unchanged apart from merging~$D$.  For a voting
rule~$f$, we say that such a deviation is \emph{valid} if each
project~$p \in D$ is satisfied in~$E_{\mathcal{P}'}$ but not
in~$E_{\mathcal{P}}$.  Finally, we say that~$\mathcal{P}$ is
\emph{stable} if there are no valid deviations by any set~$D$.

In this formulation, a deviation is a coordinated action by proposers
of projects that are not funded under the current election.  This
captures a common strategic incentive: unsuccessful proposers may
bundle to increase the chance that their (merged) proposal is
selected.


\begin{example}\label{ex:initialEx}
Take an election with the set of projects~$\{p_1, p_2, p_3, p_4\}$ and the set of voters $\{ v_1, v_2, v_3 \}$.
Let $S(p_1)=\{v_1, v_3\}$, $S(p_2)=\{v_1\}$, $S(p_3)=\{v_1, v_2\}$, and $S(p_4)=\{v_1, v_2, v_3\}$.
Further, set the project costs so that $\cost(p_1)=\cost(p_2)=\cost(p_3)=4$ while $\cost(p_4)=12$.
Also, let $\budget = 12$ and let $p_4$ be last in the tie-breaking order.

Let the compatibility graph have two connected components: A path $p_1 - p_2 - p_3$ and an isolated vertex $p_4$.
Let the voting rule be \basicAV{}.
In this election the only funded project is $p_4$, as it has the
largest set of supporters and its cost amounts to the entire budget.
However, in the coalitional election
$\{ \{p_1, p_2, p_3\}, \{p_4\} \}$, the first coalition is funded (it
has the same support as $p_4$ but is preferred by tie-breaking).
Thus, ICE is not stable.
\end{example}

\section{Existence of Stable Coalitional Elections}

We start our investigation by asking whether it is ever beneficial
for groups of projects to merge, i.e., to deviate from the independent
coalitional election.  For some rules, such as \costAV{}, \Phragmen{},
and \MesApr{}, ICE is always stable and the proposers have no
incentive to merge their projects. For others, such as \basicAV{} and
\MesCost{}, ICE may fail to be stable. In the former case, the
intuition is that the rules treat support relative to cost in a way
that makes bundling unattractive: merging increases cost in the same
``currency'' in which the rule evaluates projects.

\begin{theorem}\label{thm:ICSStable}
For \costAV{}, \Phragmen{}, and \MesApr{}, ICE is always stable.
\end{theorem}


\begin{proof}
We first establish a technical lemma that lets us analyze \Phragmen{} in the same way as AV/Cost.

\begin{lemma}\label{lem:phragasAVover}
If project $p$ is selected in round $i$ of the \Phragmen{} procedure,
then it minimizes
$\frac{\cost(p)-\sum_{v\in S(p)}b_v^i}{|S(p)|}$
among the projects that still fit, where $b^i_v$ is the endowment of
voter $v$ at the beginning of round $i$.
\end{lemma}
\begin{proof}
This follows directly from the continuous-time definition: The first
project to reach its cost threshold is the one with the smallest
additional time required, which corresponds to minimizing the displayed
expression.
\end{proof}

We show that no coalition consisting only of projects that are unfunded
under ICE can form a valid deviation.

\paragraph{AV/Cost.}
Let $D$ be any coalition of projects that are not funded under
ICE. Consider the first round in which $D$ is selected in the
deviating election. Before this round, the two runs are identical.
Let $p^\star \in D$ maximize
$\frac{|S(p)|}{\cost(p)}$ (breaking ties by~$\succ$).
Since $S(D)=\bigcup_{p\in D} S(p)$ and
$\cost(D)=\sum_{p\in D} \cost(p)$, we have
$\textstyle \frac{|S(D)|}{\cost(D)}
\le
\frac{|S(p^\star)|}{\cost(p^\star)}$.
Moreover, whenever $D$ fits, $p^\star$ also fits because
$\cost(p^\star)\le \cost(D)$. If the displayed inequality is
strict, then $p^\star$ strictly outranks $D$. If equality holds,
then equality must hold throughout: the supporter sets of the members of
$D$ are pairwise disjoint and all members have the same AV/Cost
score. Hence the $\succ$-best member of $D$ ties the coalition and
has the same inherited tie-breaking priority. Thus $D$ cannot be
selected while all of its members are not.

\paragraph{\Phragmen{}.}
Consider the first round $i$ in which a coalition $D$
consisting only of projects not funded under ICE is selected in the
deviating election. Before this round, the two runs are identical, and
so the current endowments $(b^i_v)_{v\in V}$ are the same.
By Lemma~\ref{lem:phragasAVover}, \Phragmen{} selects a project minimizing
$\textstyle \frac{\cost(p)-\sum_{v\in S(p)}b_v^i}{|S(p)|}$,
among those that still fit.
In that round, the coalition would have the ``score''
$\textstyle \frac{\cost(D)
-\sum_{v\in S(D)}b_v^i}
{|S(D)|}$.
Let $p^\star\in D$ minimize the displayed score among the
members of $D$, breaking ties by~$\succ$. Then
\[
\begin{aligned}
\frac{\cost(p^\star)-\sum_{v\in S(p^\star)}b_v^i}{|S(p^\star)|}
&\le
\frac{\sum_{p\in D}
\left(\cost(p)-\sum_{v\in S(p)}b_v^i\right)}
{\sum_{p\in D}|S(p)|}\\
&\le
\frac{\cost(D)-\sum_{v\in S(D)}b_v^i}{|S(D)|}.
\end{aligned}
\]
Also, whenever $D$ fits, every member of $D$ fits.
If the minimum member score is strictly smaller than the coalition's score,
a member of $D$ is selected earlier under ICE. Otherwise the
minimum member score equals the coalition's score; then the weighted-average
inequality forces every member to have this same score. In particular, the
$\succ$-best member ties the coalition and has the coalition's inherited
tie-breaking priority.
Hence $D$ cannot become newly selected ahead of all its
members, and so it cannot form a valid deviation.

\paragraph{\MesApr{}.}

Assume, for a contradiction, that a set $D$ of unfunded projects under
ICE forms a valid deviation. Consider the first round in which the merged
coalition $D$ is selected in the deviating election. Before this round, the
ICE run and the deviating run of \MesApr{} are identical, so the endowments
$(b_v)_{v\in V}$ are the same.

In this round, $D$ is selected.
Thus, $D$ is $\rho$-affordable, i.e.,
$
\sum_{v\in S(D)}\min(b_v,\rho)
=
\cost(D).
$
Since $S(D)=\bigcup_{p\in D}S(p)$ and
$\cost(D)=\sum_{p\in D}\cost(p)$, we have
$
\sum_{p\in D}
\sum_{v\in S(p)}\min(b_v,\rho)
\ge
\sum_{v\in S(D)}\min(b_v,\rho)
=
\sum_{p\in D}\cost(p).
$
Hence some project $p\in D$ satisfies
$
\sum_{v\in S(p)}\min(b_v,\rho)\ge \cost(p)
$. 
If this inequality is strict for some $p\in D$, then $p$ is
$\rho'$-affordable for some $\rho'<\rho$.
Since the projects outside $D$ are the same in both runs,
in the ICE run, \MesApr{} would select a project from $D$ before
selecting any project with affordability parameter~$\rho$, a
contradiction.

Otherwise, the inequality is not strict for any project
$p\in D$.
Together with the previous inequality, this implies that every project
$p\in D$ satisfies
$\sum_{v\in S(p)}\min(b_v,\rho)=\cost(p)$.
Thus the tie-breaking-best project of $D$ is
$\rho$-affordable, and \MesApr{} would select this project from $D$
under ICE in this round.
This contradicts the choice of $D$ as a set of projects that are
unfunded under ICE.

Therefore, no valid deviation exists, and ICE is stable.
\end{proof}

Unfortunately, neither \basicAV{} nor \MesCost{} guarantees
stability of independent coalitional elections.

\begin{theorem}\label{thm:ICSUnstable}
For \basicAV{} and \MesCost{}, ICE is not guaranteed to be stable.
\end{theorem}

\begin{proof}
Consider the following instance. Let
$P=\{p_1,p_2,p_3\}$, $V=\{v_1,\dots,v_4\}$, $\budget=4$,
$\cost(p_1)=\cost(p_2)=2$, and $\cost(p_3)=3$. Moreover, let
$S(p_1)=\{v_1,v_2\}$,
$S(p_2)=\{v_3,v_4\}$, and 
$S(p_3)=\{v_1,v_2,v_3\}$.
Under ICE, both \basicAV{} and \MesCost{} select $p_3$ first: for
\basicAV{}, $p_3$ has the largest support, while for \MesCost{} it is
$\nicefrac{1}{3}$-affordable, whereas $p_1$ and $p_2$ are only
$\nicefrac{1}{2}$-affordable. After selecting $p_3$, no further project
can be funded.

Now merge the two unfunded projects into
$D=\{p_1,p_2\}$. This coalition has cost $4$ and support
$4$, while $p_3$ has support $3$. Hence \basicAV{} selects
$D$. Similarly, under \MesCost{}, $D$ is
$\nicefrac{1}{4}$-affordable, while $p_3$ is only
$\nicefrac{1}{3}$-affordable, so \MesCost{} also selects
$D$. Thus the unfunded projects $p_1$ and $p_2$ form a valid
deviation from ICE. Therefore, ICE is not stable.
\end{proof}

Yet, there is a notable difference between the two rules: \MesCost{}
guarantees stability of independent coalitional elections with
plurality profiles and $\basicAV{}$ does not.

\begin{theorem}\label{thm:MESCostPluralityStable}
For \MesCost{} with an arbitrary (not necessarily complete) compatibility graph, the ICE is always stable on plurality profiles.
\end{theorem}

\begin{proof}
In a plurality profile, the supporter sets of distinct projects are pairwise
disjoint.  Consider an unfunded project $p$ under the ICE.  The voters in
$S(p)$ approve no project other than $p$, so they are never charged during the
ICE run.  Thus they keep their initial balances throughout the run.  If their total initial balance were at least $\cost(p)$, then $p$ would remain
affordable until selected, which is a contradiction.  Hence every unfunded project $p$
satisfies
\[
\sum_{v\in S(p)}\frac{\budget}{|V|}<\cost(p).
\]

Now take any set $D$ of unfunded projects.  Since the supporter sets are
disjoint,
\[
\sum_{v\in S(D)}\frac{\budget}{|V|}
=
\sum_{p\in D}\sum_{v\in S(p)}\frac{\budget}{|V|}
<
\sum_{p\in D}\cost(p)
=
\cost(D).
\]
Thus, even at the initial balances, the supporters of $D$ cannot pay for the
merged coalition.  Balances only decrease during a \MesCost{} run, so $D$ can
never become affordable after merging.  Therefore no connected set of unfunded
projects can be a valid deviation, regardless of the compatibility graph.
\end{proof}

That said, for both \basicAV{} and \MesCost{}, there always is some
stable coalitional election, even if different from ICE.

\begin{theorem}\label{thm:StableExists}
\basicAV{} and~\MesCost{} always admit a stable coalitional election.
\end{theorem}


\begin{proof}
We argue separately for the two rules.

\paragraph{\basicAV{}.}
Initialize $R:=P$ and $B:=\budget$, and build a partition $\mathcal{P}$ greedily.
While there exists a nonempty coalition $C\subseteq R$ that is connected in
$G[R]$ and satisfies $\cost(C)\le B$, choose
$C^\star \in \arg\max\{|S(C)| : C\subseteq R,\ C\text{ connected in }G[R],\
\cost(C)\le B\}$, breaking ties by $\succ$. 
Add $C^\star$ to $\mathcal{P}$, and set
$R:=R\setminus C^\star$ and $B:=B-\cost(C^\star)$.
When no such coalition exists, put each project in $R$ in a singleton coalition.

By construction, \basicAV{} on $E_{\mathcal{P}}$ selects the chosen coalitions
in this order. Indeed, at every step, no connected coalition of the still
unselected projects that fits the remaining budget has larger support, or wins
the tie-breaking, against the chosen coalition. Hence a coalition of unfunded
projects cannot be selected before any chosen coalition. When the process stops,
no connected coalition of the remaining projects fits the residual budget, so no
unfunded set can merge into a coalition that would be selected. Hence
$\mathcal{P}$ is stable.

\paragraph{\MesCost{}.}
Initialize $R:=P$ and give each voter their initial endowment
$b_v=\nicefrac{\budget}{|V|}$. For a connected coalition $C\subseteq R$, let
$\rho(C)$ be its affordability parameter with respect to the current
endowments, and set $\rho(C)=\infty$ if $C$ is not affordable. While some
nonempty connected coalition $C\subseteq R$ has $\rho(C)<\infty$, choose
$C^\star \in \arg\min\{\rho(C): C\subseteq R,\ C\text{ connected in }G[R]\}$,
breaking ties by $\succ$. Add
$C^\star$ to $\mathcal{P}$, update the endowments as in \MesCost{}, and set
$R:=R\setminus C^\star$. When no such coalition exists, put each project in
$R$ in a singleton coalition.

By construction, \MesCost{} on $E_{\mathcal{P}}$ selects the chosen coalitions
in this order. Indeed, at every step, no connected coalition of the still
unselected projects has smaller affordability parameter, or wins the
tie-breaking, against the chosen coalition. Hence a coalition of unfunded
projects cannot be selected before any chosen coalition. When the process stops,
no connected coalition of the remaining projects is affordable, so no unfunded
set can merge into a coalition that would be selected. Hence $\mathcal{P}$ is
stable.
\end{proof}

The results of this section call for two comments. First, our voting
rules form two groups: The first one consists of \basicAV{} and
\MesCost{}, for which ICE may not be stable (and we only have an
exponential-time construction of a stable coalitional election). The
second one consists of \costAV{}, \Phragmen{}, and \MesApr{}, for which ICE
is always stable.  This differentiates the two variants of MES,
reinforcing the results of~\citet{faliszewski2024strategic}, who found
a similar separation in the context of choosing project costs.

Second, while Theorem~\ref{thm:StableExists} guarantees the existence
of a stable coalitional election, it does not imply that one can be
found efficiently, and the stable coalitional election may differ
substantially from the original one.  So, we next study the
computational complexity of testing the stability of~ICE, both under
\basicAV{} and \MesCost{}.

\section{Computational Aspects of Stability}
Given the above results, we ask for the complexity of testing ICE
stability under $\basicAV{}$ and $\MesCost{}$.  Indeed, detecting
stability is relevant both for predicting strategic behavior and for
auditing a rule's vulnerability (in \Cref{sec:possible-necessary-funding} we also provide
preliminary results on checking if a given coalition can be funded in
some coalitional election, or if it is guaranteed to be funded
regardless of what other coalitions form).  Formally, we consider the
following problem:


\begin{table}[htbp]
	\centering
    \renewcommand{\arraystretch}{1.2}
	\begin{tabular}{lp{6.2cm}}
          \toprule
          \multicolumn{2}{c}{\textsc{Stability of Independent Elections}} \\
          \midrule
          {\small{\textbf{Input:}}} & Indep. coalitional election $E$ 
                                      and rule~$f$.\\
          {\small{\textbf{Question:}}} & Is $E$ stable with respect to $f$?\\
          \bottomrule
	\end{tabular}
\end{table}

\begin{table}[t]%

 \centering \setlength{\tabcolsep}{3.8pt}
  \vspace{2mm}%

  \scalebox{1}{%
            \begin{tabular}{r|ccccc}

		& Plurality & Party-list 
		& Laminar & General\\[1pt] \midrule

    \textsc{Arbitrary Graph} & & & &  \\[4pt]
		\basicAV{} & \(\conp\) & \(\conp\) & \(\conp\) & \(\conp\) & \\[-4pt]

								&\footnotesize\Shcref{thm:ICSStructuredHard} & \footnotesize\Shcref{thm:ICSStructuredHard} & \footnotesize\Shcref{thm:ICSStructuredHard} & \footnotesize\Shcref{thm:basicAVmergePoly} & \\

        \MesCost{} & \(\p\) & \(\p\) & \(\conp\) & \(\conp\) \\[-4pt]

								&\footnotesize\Shcref{thm:MESCostPluralityStable} & \footnotesize\Shcref{thm:MESCostPartyListPoly} & \footnotesize\Shcref{thm:MESCostLaminarHard} & \footnotesize\Shcref{thm:basicAVmergePoly} & \\

            \hdashline \\ [-4pt]            
  \textsc{Complete Graph} & & & & \\[4pt]
  
		\basicAV{} & pseudo-P & pseudo-P & pseudo-P & \(\conp\) \\[-4pt]

								& \footnotesize\Shcref{thm:ICSStructured} & \footnotesize\Shcref{thm:ICSStructured} & \footnotesize\Shcref{thm:ICSStructured} & \footnotesize\Shcref{prop:ICEHardCompatibility} \\

        \MesCost{} & P & P & pseudo-P & \(\conp\)  \\[-4pt]

								& \footnotesize\Shcref{thm:MESCostPluralityStable} & \footnotesize\Shcref{thm:MESCostPartyListPoly} & \footnotesize\Shcref{thm:MESCostStructured} & \footnotesize\Shcref{prop:ICEHardCompatibility} \\

            \bottomrule
                      \end{tabular}
                      }%

\caption{Computational complexity results for checking the stability of an ICE. Here pseudo-\(\p\) means pseudo-polynomial in the budget, hence polynomial whenever costs and the budget are polynomially bounded.}\label{tab:results}
\end{table}

If the number of connected subsets in the compatibility graph is
polynomially bounded then we can verify all possible deviations
directly.  This gives tractability, e.g., for compatibility graphs
that are unions of paths and cycles.

\begin{proposition}\label{lem:basicAVmergePoly}
For \basicAV{} and \MesCost{}, \textnormal{\textsc{Stability of Independent Elections}} is polynomial-time solvable if the compatibility graph has a polynomially bounded number of connected subsets.
\end{proposition}

\begin{proof}
Given the compatibility graph $G=(P,\mathcal R)$, we can enumerate its connected subsets with polynomial delay.
Under our model, any deviating coalition must be connected in $G$, and if the number of connected subsets is polynomially bounded, then we can iterate over all of them in polynomial time.
For each connected subset $D$, we can check in polynomial time (by a single run of \basicAV{} or \MesCost{}) whether merging the projects in $D$ is a valid deviation from the independent coalitional election.
Thus, we can decide stability in polynomial time.
\end{proof}

However, the problem becomes more challenging even for slightly more
involved graphs, such as \emph{caterpillar trees} (a graph is a
caterpillar tree if it contains a path and every vertex not on the
path is directly connected to it).


\begin{theorem}\label{thm:basicAVmergePoly}
For \basicAV{} and \MesCost{}, \textnormal{\textsc{Stability of Independent Elections}} is coNP-complete even if the compatibility graph is a caterpillar.
\end{theorem}

\begin{proof}
  Membership in coNP follows as a ``no'' instance (instability) has a
  polynomially verifiable certificate: a set of projects that forms a
  valid deviation.

  For coNP-hardness, we reduce from \textsc{Restricted Exact Cover by
    3-Sets} (RX3C). In RX3C, we are given a set $X$ of $3t$ elements
  and a collection $\mathcal S$ of three-element subsets of $X$, where every
  element belongs to exactly three sets; hence $|\mathcal S|=3t$. We ask
  whether there is a subcollection $\mathcal S^*\subseteq\mathcal S$ in which every
  element belongs to exactly one set.  RX3C is well-known to be
  NP-complete~\citep{gonzalez1985clustering}.  Without loss of
  generality, we assume $t\ge 2$.

  Given an RX3C instance $(X,\mathcal S)$, we construct an election as follows.
  We form a special voter $v_e$ and for each $x\in X$ form an
  \emph{element voter} $v_x$. Altogether, there are $3t+1$
  voters. 
  For each set $s\in\mathcal S$ we create a \emph{subset project} $p_s$ with
  cost $\cost(p_s)=3$, approved by $\{v_x:x\in s\}\cup\{v_e\}$.  We also
  create a project $p^*$ with cost $\cost(p^*)=3t+1$, approved by all
  voters, and $|\mathcal S|+1$ \emph{caterpillar projects}
  $q_1,\dots,q_{|\mathcal S|+1}$, each approved only by $v_e$ and each with
  cost $\cost(q_i)=\frac{1}{|\mathcal S|+1}$.  We set $\budget=3t+1$ and place
  $p^*$ last in the tie-breaking order.

  The compatibility graph is a caterpillar where the caterpillar projects
  form the path and every other project ($p^*$ and each~$p_s$) is
  attached to it as a leaf.

  Originally, only $p^*$ is funded in this election. Indeed, under
  \basicAV{}, it has strictly more approvals than any other singleton
  project, and under \MesCost{} a direct comparison of the
  affordability parameters shows that it is considered first. Funding
  it exhausts the budget.

  If the RX3C instance is positive, let $\mathcal S^*\subseteq\mathcal S$ be an exact
  cover of size $t$. The coalition consisting of the corresponding $t$
  subset projects, together with all the caterpillar ones, is
  connected, costs $3t+1=\budget$, and is approved by all voters. It
  ties $p^*$ under both rules and is considered before $p^*$ by
  tie-breaking, so it is a valid~deviation.

  Conversely, if the RX3C instance is negative, any feasible coalition not containing $p^*$ contains at most $t$ subset projects; if all element voters approved it, these projects would form an exact cover, a contradiction. Hence it has fewer than $3t+1$ supporters and cannot precede $p^*$ under either rule. Thus $p^*$ remains the only funded project and no valid deviation exists.
\end{proof}

\paragraph{Complexity on Structured Domains.}\label{subsec:strucDom}

ICE stability testing remains intractable even under severe restrictions on
the voter profile. For \basicAV{}, the problem is hard even on plurality
profiles. For \MesCost{}, it is hard on laminar profiles, although ICE is
always stable on plurality profiles and stability testing is polynomial-time
solvable on party-list profiles.


\begin{theorem}\label{thm:ICSStructuredHard}
For \basicAV{}, \textnormal{\textsc{Stability of ICE}} is coNP-complete on plurality profiles.
\end{theorem}

\begin{proof}
Membership of the non-stability problem in NP is clear: a certificate is a
connected set $D$ of unfunded projects, and we can simulate \basicAV{} after
merging $D$.

For hardness, we reduce from \textsc{Connected Vertex Cover}. An
instance consists of an undirected graph $G=(U,F)$ and an integer $k$;
the question is whether there exists a connected vertex cover
$S\subseteq U$ with $|S|\le k$. This problem is NP-complete
\cite{garey1977rectilinear}; see also
\cite{escoffier2010complexity}.

Let $m=|F|$, let $n=|U|$, and assume $m\ge 3$; smaller cases are
direct. Set $L=m+k+1$.

For every vertex $u\in U$ create a project $p_u$ of cost $1$, and for every
edge $e\in F$ create a project $p_e$ of cost $1$. Add two dummy projects
$x$ and $y$ with
\[
\cost(x)=1,\qquad \cost(y)=m+k,\qquad \budget=m+k+1.
\]
For every vertex $u\in U$, add one voter approving only $p_u$, and for every
edge $e\in F$, add $L$ voters approving only $p_e$. Add $mL+n+1$ voters
approving only $x$, and add $mL$ voters approving only $y$. Thus the profile
is plurality, and every project has at least one supporter.

The compatibility graph is defined as follows. Among the vertex-projects, copy
the graph $G$: connect $p_u$ and $p_{u'}$ whenever $\{u,u'\}\in F$. For each
edge $e=\{a,b\}$, connect $p_e$ to $p_a$ and to $p_b$. The projects $x$ and
$y$ are isolated. The tie-breaking order satisfies
\[
x\succ y\succ p
\qquad\text{for every vertex- or edge-project }p.
\]

Under the ICE, \basicAV{} selects $x$ first, because its score is
$mL+n+1$. The remaining budget is $m+k$, so $y$ is selected second,
because its score is $mL$, while every edge-project has score $L$ and every
vertex-project has score $1$. The budget is then exhausted. Hence all vertex-
and edge-projects are unfunded under the ICE.

Suppose first that $G$ has a connected vertex cover $S$ of size at most $k$.
Let
\[
D=\{p_e:e\in F\}\cup\{p_u:u\in S\}.
\]
Then $\cost(D)=m+|S|\le m+k$, so $D$ is affordable after $x$ has been
selected. Its score is $mL+|S|>mL$, and therefore it beats $y$. The set
$D$ is connected in the compatibility graph: the projects
$\{p_u:u\in S\}$ are connected because $G[S]$ is connected, and every
edge-project is adjacent to at least one selected endpoint because $S$ is a
vertex cover. Thus $D$ is selected in round $2$ after merging, so the ICE is
not stable.

Conversely, assume that the ICE is not stable. No valid deviation can be
selected before $x$: any coalition consisting of vertex- and edge-projects has
score at most $mL+n$, while $x$ has score $mL+n+1$. Since only unfunded
projects may deviate, a deviating set cannot contain $x$ or $y$.
After round $2$, the remaining budget is zero. Hence some connected set $D$ of
vertex- and edge-projects is selected in round $2$, and so
$\cost(D)\le m+k$
and
$|S(D)|>mL$.

The tie case does not help, because $y$ is preferred to every vertex- or
edge-project.

The set $D$ must contain all $m$ edge-projects. Indeed, if it omitted some
edge-project, then, since every project in $D$ has cost $1$ and
$\cost(D)\le m+k$, its score would be at most
\[
(m-1)L+(m+k)<mL,
\]
where the inequality follows from $L=m+k+1$. This contradicts
$|S(D)|>mL$.

Let $S=\{u\in U:p_u\in D\}$.
Since all edge-projects have cost $1$, the bound $\cost(D)\le m+k$ gives
$|S|\le k$. For an edge $e=\{a,b\}$, the project $p_e$ has neighbors only
$p_a$ and $p_b$. Because $D$ is connected and contains $p_e$, at least one of
these endpoint projects belongs to $D$. Thus $S$ is a vertex cover.

Finally, $G[S]$ is connected. If $u,v\in S$, take a path in the connected graph
induced by $D$ from $p_u$ to $p_v$. Whenever the path uses a segment
$p_a,p_e,p_b$, replace it by the edge $\{a,b\}$ of $G$. This gives a walk in
$G[S]$ from $u$ to $v$. Hence $S$ is a connected vertex cover of size at most
$k$.

Therefore, the ICE instance is unstable if and only if the
original \textsc{Connected Vertex Cover} instance is positive. This proves
NP-hardness of non-stability and, with membership in coNP,
coNP-completeness of \textsc{Stability of ICE}.
\end{proof}

\begin{theorem}\label{thm:MESCostPartyListPoly}
For \MesCost{}, \textnormal{\textsc{Stability of ICE}} can be decided in
polynomial time on party-list profiles.
\end{theorem}

\begin{proof}
Let $P_1,\ldots,P_t$ be the distinct nonempty approval sets in the
party-list profile. Since every project has at least one supporter, these
sets form a partition of $P$. Let $V_j$ be the voters
approving the projects in $P_j$, and put
\[
n_j=|V_j|,
\qquad
\beta=\frac{\budget}{|V|},
\qquad
B_j=n_j\beta.
\]
Thus $n_j>0$, $B_j$ is the total initial endowment of party $j$, and
the voters within each party have equal balances throughout every
\MesCost{} run.

Run \MesCost{} under the ICE and let $U$ be the set of unfunded
projects. We first show that the ICE is unstable if and only if there
exists a connected set $D\subseteq U$ intersecting at least two parties
such that
\begin{equation}\label{eq:party-list-affordable}
\cost(D)
\le
\sum_{j:D\cap P_j\ne\emptyset}B_j.
\end{equation}

Suppose first that $D$ is a valid deviation. Since the merged coalition
is eventually selected, it is affordable at the time of its selection.
Balances only decrease, so it was also affordable at the initial
balances, which gives \eqref{eq:party-list-affordable}.

Moreover, $D$ must intersect at least two parties. Otherwise, suppose
that $D\subseteq P_j$, and let $p$ be the highest-priority project in
$D$. The coalition $D$ has the same supporters and tie-breaking
position as $p$, while $\cost(D)\ge\cost(p)$. Whenever $D$ is
affordable, $p$ is also affordable, and both have affordability
parameter $1/n_j$. At the first round in which the two runs differ,
either the ICE selects a project from $D$, in which case the deviation
is not valid, or it selects an outside proposal preferred to $p$ and
hence also to $D$, in which case the deviating run must select the same
proposal. Thus, no such deviation is valid.

Conversely, suppose that $D\subseteq U$ is connected, intersects at
least two parties, and satisfies \eqref{eq:party-list-affordable}. Let
\[
N_D=\sum_{j:D\cap P_j\ne\emptyset}n_j.
\]
At the initial balances, the merged coalition is affordable with
parameter
\[
\rho(D)=\frac1{N_D}.
\]
Every singleton project from a party represented in $D$, whenever
affordable, has parameter $1/n_j$. Since $D$ intersects at least two
parties,
\[
\frac1{N_D}<\frac1{n_j}
\]
for every represented party $j$. Hence no project from these parties
is selected before $D$. Projects from other parties may be selected
first, but they do not affect the balances of the supporters of $D$.
Therefore, $D$ remains affordable and is eventually selected. Since
all projects in $D$ are unfunded under the ICE, this is a valid
deviation.

It remains to decide whether a set satisfying
\eqref{eq:party-list-affordable} exists. We show that it suffices to
consider stars.

Let $D$ be such a set and let $T$ be a spanning tree of the graph
induced by $D$. Contract every maximal connected subtree of $T$ whose
vertices belong to the same party. This gives a tree $Q$ with at least
two vertices. For every party $P_j$ represented in $D$, assign its
budget $B_j$ to one corresponding vertex of $Q$, and assign zero to
all other vertices of that party. For each $C\in V(Q)$, let
$\alpha(C)$ be its assigned amount and define
\[
w(C)=\alpha(C)-\sum_{p\in C}\cost(p).
\]
Then
\[
\sum_{C\in V(Q)}w(C)
=
\sum_{j:D\cap P_j\ne\emptyset}B_j-\cost(D)
\ge0.
\]

We use the following elementary observation. Every connected
vertex-weighted graph with at least two vertices and nonnegative total
weight contains a star of nonnegative total weight whose leaves have
nonnegative weight. Indeed, if two nonnegative vertices are adjacent,
their edge is such a star. Otherwise, the nonnegative vertices are
independent. If every negative vertex together with all its
nonnegative neighbors had negative total weight, summing these
inequalities over all negative vertices would give a value at least
the total weight of the graph but strictly below zero, a contradiction.

Apply this observation to $Q$. Let $C$ be the center of the resulting
star and $L_1,\ldots,L_s$ its leaves. Thus,
\[
w(C)+\sum_{\ell=1}^s w(L_\ell)\ge0,
\qquad
w(L_\ell)\ge0.
\]
Since project costs are positive, every nonnegative leaf must be the
vertex to which the budget of its party was assigned. Hence the leaves
belong to distinct parties, none of which is the party of $C$.

For every $\ell$, let $\{p_\ell,q_\ell\}$ be the edge of $T$ joining
$C$ and $L_\ell$, where $p_\ell\in C$ and $q_\ell\in L_\ell$. If
$L_\ell$ belongs to $P_{j_\ell}$, then
\[
B_{j_\ell}-\cost(q_\ell)
\ge
B_{j_\ell}-\sum_{q\in L_\ell}\cost(q)
=
w(L_\ell)
\ge0.
\]
Put
\[
g_\ell=B_{j_\ell}-\cost(q_\ell).
\]
Let $P_a$ be the party containing $C$. Since the amount assigned to
$C$ is at most $B_a$, we obtain
\[
B_a-\sum_{p\in C}\cost(p)+\sum_{\ell=1}^s g_\ell\ge0.
\]
For every attachment vertex $p\in C$, let
\[
G_p=\sum_{\ell:p_\ell=p}g_\ell.
\]

If $B_a-\cost(p)+G_p<0$ for every attachment vertex, then summing over
the distinct attachment vertices and using $B_a\ge0$ gives
\[
\sum_{p\in C}\cost(p)
\ge
\sum_{p\text{ attachment}}\cost(p)
>
B_a+\sum_{\ell=1}^s g_\ell,
\]
contradicting the preceding inequality.
Therefore, some attachment vertex $p\in C$ satisfies
\[
B_a-\cost(p)+G_p\ge0.
\]
Taking $p$ together with all $q_\ell$ such that $p_\ell=p$ gives a
star satisfying \eqref{eq:party-list-affordable}.

It therefore suffices to search for such stars. For every
$p\in U\cap P_a$ and every party $j\ne a$, define
\[
d_{p,j}
=
\min\{\cost(q):
q\in U\cap P_j,\ \{p,q\}\in\mathcal R\},
\]
where $d_{p,j}=\infty$ if no such neighbor exists, and put
\[
g_{p,j}=B_j-d_{p,j}.
\]
For a fixed center $p$, retain the cheapest neighbor from each
neighboring party; if there is no such party, skip $p$. The best nonempty
choice consists of all parties with $g_{p,j}>0$, if any exist; otherwise,
it consists of one party maximizing $g_{p,j}$. The ICE is unstable exactly
when, for some
center $p\in U\cap P_a$, this choice satisfies
\[
B_a-\cost(p)+\sum_{j\in J}g_{p,j}\ge0.
\]

After running \MesCost{} once under the ICE, these values can be
computed by scanning the compatibility edges. Hence the algorithm runs
in polynomial time.
\end{proof}

\begin{theorem}\label{thm:MESCostLaminarHard}
For \MesCost{}, \textnormal{\textsc{Stability of ICE}} is coNP-complete
on laminar profiles.
\end{theorem}

\begin{proof}
The problem belongs to coNP because non-stability has a polynomially
verifiable certificate: given a deviating coalition, we check that it is
connected, simulate \MesCost{} under the ICE and after the merge, and
verify that every project in the coalition is unfunded under the ICE but
satisfied after the deviation.

For coNP-hardness, we reduce from the NP-complete decision version of
\textsc{Steiner Tree}~\cite{garey1979computers}. Let
\[
(H=(Z,F),R,(c_e)_{e\in F},K)
\]
be an instance, where $R\subseteq Z$ is the terminal set, the edge
costs are positive integers, and the question is whether $H$ contains
a connected subgraph spanning $R$ whose total edge cost is at most
$K$.

We may assume that
$k:=|R|\ge2$
and $K\ge1$. We may also assume that $c_e\le K$ for every
$e\in F$, since edges of cost greater than $K$ can be deleted.

Set
$L=2|Z|+1$ and
$\beta=LK+2|Z|$.

We create one vertex project $p_z$ for every $z\in Z$, one edge
project $p_e$ for every $e\in F$, and one blocking project $q$.
Their costs are
\[
\cost(p_z)=
\begin{cases}
\beta+2, & z\in R,\\
2,       & z\notin R,
\end{cases}
\]
\[
\cost(p_e)=Lc_e
\qquad\text{for every }e\in F,
\]
and
\[
\cost(q)=k\beta.
\]

The compatibility graph on the vertex and edge projects is the incidence
graph of $H$: for every edge $e=\{z,z'\}$, the project $p_e$ is
adjacent precisely to $p_z$ and $p_{z'}$. The blocking project $q$
is isolated.

We introduce the following $2k$ voters:
\[
v_0,
\qquad
v_r\text{ for every }r\in R,
\qquad
w_1,\ldots,w_{k-1}.
\]
Their approval sets are
\[
A(v_0)
=
\{q\}
\cup
\{p_z:z\in Z\}
\cup
\{p_e:e\in F\},
\]
\[
A(v_r)=\{p_r\}
\qquad\text{for every }r\in R,
\]
and
\[
A(w_i)=\{q\}
\qquad\text{for every }i\in[k-1].
\]

This is a laminar profile according to the definition above. Indeed,
the singleton ballots $\{p_r\}$ are pairwise disjoint, they are
disjoint from $\{q\}$, all ballots $\{q\}$ are equal, and every
singleton ballot is contained in $A(v_0)$.

Set the PB budget to
$\budget=2k\beta$.
Since there are $2k$ voters, every voter initially has balance
$\frac{\budget}{2k}=\beta$.

Finally, place $q$ above every vertex and edge project in the
tie-breaking order. Thus, $q$ is also preferred to every coalition
consisting only of vertex and edge projects.

We first describe the outcome under the ICE. The blocking project $q$
has $k$ supporters, namely $v_0,w_1,\ldots,w_{k-1}$, and cost
$k\beta$. Hence it is $\nicefrac{1}{k}$-affordable.

Each terminal project $p_r$ has two supporters, $v_0$ and $v_r$,
and is $\nicefrac{1}{2}$-affordable. Every nonterminal vertex project
and every edge project has only $v_0$ as a supporter and, whenever it
is affordable, has affordability parameter $1$.

Thus, $q$ is selected first. When $k=2$, it ties the terminal
projects and wins by tie-breaking; when $k>2$, it has a strictly
smaller affordability parameter.

The selection of $q$ removes the entire balance $\beta$ of
$v_0,w_1,\ldots,w_{k-1}$. Afterwards, a terminal project $p_r$ has
only the balance $\beta$ of voter $v_r$, whereas
$\cost(p_r)=\beta+2$.

All nonterminal vertex projects and all edge projects have no supporter
with positive remaining balance. Consequently, no vertex or edge
project is selected under the ICE.

Suppose first that the \textsc{Steiner Tree} instance is positive. Since
all edge costs are positive, there exists a tree $T$ spanning $R$ such
that
\[
\sum_{e\in E(T)}c_e\le K.
\]
Consider the coalition
\[
D
=
\{p_z:z\in V(T)\}
\cup
\{p_e:e\in E(T)\}.
\]
It is connected in the compatibility graph. Since it contains every
terminal project, its supporters are
\[
\{v_0\}\cup\{v_r:r\in R\},
\]
so it has $k+1$ supporters.

Its cost is
\[
\begin{split}
\cost(D)
&=
k\beta
+
2|V(T)|
+
L\sum_{e\in E(T)}c_e\\
&\le
k\beta+2|Z|+LK
=
(k+1)\beta.
\end{split}
\]
Thus, $D$ is initially affordable and has affordability parameter
\[
\rho(D)=\frac{1}{k+1}
<
\frac{1}{k}
=
\rho(q).
\]
Hence $D$ is selected before $q$. Since all projects in $D$ are
unfunded under the ICE, $D$ is a valid deviation.

Conversely, suppose that the ICE is unstable, and let $D$ be a valid
deviating coalition. Since $q$ is funded under the ICE, it cannot
belong to $D$. Thus, $D$ contains only vertex and edge projects.

Let
\[
s=|\{r\in R:p_r\in D\}|
\]
be the number of terminal projects in $D$. The supporters of $D$
are exactly $v_0$ together with the $s$ corresponding terminal
voters. Since $D$ is selected in the deviating run, it is affordable
at the initial balances, and its affordability parameter then is
\[
\rho(D)=\frac{1}{s+1}.
\]

Suppose that $s\le k-1$. Then
\[
\rho(q)=\frac1k
\le
\frac1{s+1}
=
\rho(D).
\]
In case of equality, $q$ wins by tie-breaking. Moreover, $q$
precedes every remaining singleton vertex and edge project. Therefore,
$q$ is selected before $D$.

After $q$ is selected, voter $v_0$ has zero balance. The remaining
total balance of the supporters of $D$ is $s\beta$. If $s\ge1$,
then $D$ contains $s$ terminal projects and therefore
\[
\cost(D)
\ge
s(\beta+2)
>
s\beta.
\]
If $s=0$, the supporters of $D$ have zero remaining balance.
Consequently, $D$ cannot be selected after $q$, contradicting the
validity of the deviation.

It follows that $s=k$,
so every terminal project belongs to $D$. Moreover, $D$ is initially
affordable, and hence $\cost(D)\le(k+1)\beta$.

Let $D'\subseteq D$ be an inclusion-minimal connected set containing
all terminal projects $p_r$, $r\in R$. Every edge project in $D'$
has degree at most two in the compatibility graph. It cannot have
degree one in the subgraph induced by $D'$, since it would then be a
nonterminal leaf and could be removed while preserving connectivity of
the terminal projects. Hence every edge project in $D'$ has degree
two.

Contract every edge project $p_e\in D'$. This produces a connected
subgraph of $H$ spanning $R$. Let $F'$ be its edge set and let
$Z'$ be its vertex set. Since all project costs are positive,
\[
\begin{aligned}
k\beta+2|Z'|+L\sum_{e\in F'}c_e
&= \cost(D') \\
&\le \cost(D) \\
&\le (k+1)\beta.
\end{aligned}
\]
Therefore,
\[
L\sum_{e\in F'}c_e
\le
\beta
=
LK+2|Z|.
\]

If
$\sum_{e\in F'}c_e\ge K+1$,
then
\[
L\sum_{e\in F'}c_e
\ge
L(K+1)
=
LK+2|Z|+1,
\]
a contradiction. Hence
\[
\sum_{e\in F'}c_e\le K.
\]
Thus, the original \textsc{Steiner Tree} instance is positive.

The construction is polynomial-time, proving coNP-hardness.
\end{proof}

\paragraph{Complete Compatibility Graph.}

The above hardness proofs heavily rely on the structure of compatibility graphs. However, assuming complete compatibility graphs does not help in general, as the proof of \Cref{thm:basicAVmergePoly} remains valid.


\begin{proposition}\label{prop:ICEHardCompatibility}
    For \basicAV{} and \MesCost{} with complete compatibility graphs, \textnormal{\textsc{Stability of Independent Elections}} remains coNP-complete.
\end{proposition}

\begin{proof}
Membership in coNP follows since a valid deviation can be verified in
polynomial time.

For hardness, use the RX3C reduction from
Theorem~\ref{thm:basicAVmergePoly}, with a complete compatibility graph.
An exact cover yields the same profitable coalition as before. Conversely,
without an exact cover, every feasible coalition of unfunded projects misses
an element voter and therefore has fewer than $3t+1$ supporters. Hence it
cannot beat $p^*$ under \basicAV{}. Under \MesCost{}, since all voters
initially have endowment $1$, any such coalition that is affordable has
affordability parameter larger than $1/(3t+1)$, the parameter of $p^*$.
Thus it cannot be selected before $p^*$ either.

Therefore, the reduction remains valid for a complete compatibility graph.
\end{proof}

Yet, combining complete compatibility graphs with structural
restrictions on profiles leads to tractability results.

\begin{theorem}\label{thm:ICSStructured}\label{thm:MESCostStructured}
For \basicAV{} and \MesCost{} with complete compatibility graphs, \textnormal{\textsc{Stability of ICE}} can be decided in pseudo-polynomial time on laminar profiles (hence also on party-list and plurality profiles).
\end{theorem}

\begin{proof}
    We assume that all project costs and the budget are integers; rational costs can be scaled.
    
    \paragraph{\basicAV{}.}
    Run \basicAV{} under the independent coalitional election, and let
    $w_1,\ldots,w_k$ be the selected projects in order. Set
    $W=\{w_1,\ldots,w_k\}$, $B_0=\budget$, and
    $B_{i+1}=B_i-\cost(w_{i+1})$. For $i\in\{0,\ldots,k-1\}$, let
    $\tau_i=|S(w_{i+1})|$. For every nonempty set of projects $D$, let
    $\best(D)$ be the project in $D$ with highest priority in the tie-breaking
    order.
    
    The ICE is not stable if and only if there exist
    $i\in\{0,\ldots,k-1\}$ and a nonempty set $D$ of projects unfunded under the
    ICE such that
    \begin{equation}\label{eq:threshold}
    \begin{gathered}
    \cost(D)\le B_i \quad\text{and} \quad\
    \bigl(|S(D)|>\tau_i
    \: \text{ or } \: \\
    (|S(D)|=\tau_i\ \text{ and } \best(D)\succ w_{i+1})\bigr).
    \end{gathered}
    \end{equation}
    Indeed, consider a valid deviation and the first round in which its merged
    coalition is selected. Before that round, the same projects are selected as
    in the ICE run. The merged coalition is therefore affordable and either has
    more supporters than the ICE choice in that round or defeats it by
    tie-breaking, which gives \eqref{eq:threshold}.
    
    Conversely, suppose that \eqref{eq:threshold} holds. After merging $D$, the
    merged coalition is selected no later than round $i+1$. If it is not selected
    earlier, the first $i$ rounds agree with the ICE run, and in round $i+1$ it
    defeats $w_{i+1}$. Thus, $D$ forms a valid deviation.
    
    We now show how to test \eqref{eq:threshold}. Represent the distinct voter
    approval sets by a laminar forest $\mathcal L$, ordered by inclusion. For each
    node $u$, let $A_u$ be its approval set, let
    $n_u=|\{v\in V:A(v)=A_u\}|$, and let $\mathrm{Ch}(u)$ denote its children.
    Define the set of projects local to $u$ by
    \[
    \mathrm{Loc}(u)
    =
    A_u\setminus\bigcup_{x\in\mathrm{Ch}(u)}A_x.
    \]
    These local sets are pairwise disjoint, and every project approved by at least
    one voter belongs to exactly one of them. A voter whose approval set is $A_u$
    supports a coalition $D$ exactly when $D$ contains a project in
    $\mathrm{Loc}(u)$ or in the local set of a descendant of $u$.
    
    Add a dummy root $r$ above all roots of $\mathcal L$, set $n_r=0$, and define
    \[
    \mathrm{Loc}(r)
    =
    P\setminus\bigcup_{u\text{ root of }\mathcal L}A_u.
    \]
    Thus, $\mathrm{Loc}(r)$ consists of the projects approved by no voter.
    
    Fix a round $i$. For every node $u$, including $r$, define
    \[
    \begin{aligned}
    d_u^0(i)
      &=\min\{\cost(p):p\in\mathrm{Loc}(u)\setminus W,\
                         p\preceq w_{i+1}\},\\
    d_u^1(i)
      &=\min\{\cost(p):p\in\mathrm{Loc}(u)\setminus W,\
                         p\succ w_{i+1}\},
    \end{aligned}
    \]
    where the minimum of an empty set is $\infty$. Since all costs are positive,
    it is sufficient to retain the cheapest local project of each tie-breaking
    type.
    
    For each node $u$, budget $b\le B_i$, and
    $\alpha,\sigma\in\{0,1\}$, let $F_u^{\alpha,\sigma}[b]$ be the maximum
    number of covered voters whose approval sets correspond to nodes in the
    subtree rooted at $u$, using projects of total cost at most $b$. Here,
    $\alpha=1$ records that at least one project is chosen in this subtree, while
    $\sigma=1$ records that some chosen project is preferred to $w_{i+1}$.
    
    At node $u$, the local possibilities are to choose no project from
    $\mathrm{Loc}(u)$, to choose a project of cost $d_u^0(i)$, or to choose a
    project of cost $d_u^1(i)$. Combine these possibilities with the tables of
    the children using standard knapsack convolution, joining both Boolean states
    by disjunction. Once all children have been processed, add $n_u$ to every
    entry with $\alpha=1$, since in that case all voters with approval set $A_u$
    are covered.
    
    The table at the dummy root combines all components and also includes
    unsupported projects. A deviation satisfying \eqref{eq:threshold} exists for
    round $i+1$ exactly when
    $F_r^{1,0}[B_i]>\tau_i$ or $F_r^{1,1}[B_i]\ge\tau_i$.
    For a fixed $i$, the dynamic program takes
    $O((|P|+|V|)B_i^2)\subseteq O((|P|+|V|)\budget^2)$ time. Over all rounds,
    the running time is $O(k(|P|+|V|)\budget^2)$.
    
    \paragraph{\MesCost{}.}
    Run \MesCost{} under the ICE, and let $w_1,\ldots,w_k$ be the funded projects
    in order. Set $W=\{w_1,\ldots,w_k\}$. For
    $i\in\{0,\ldots,k-1\}$, let $b_v^i$ be the balance of voter $v$ at the
    beginning of round $i+1$, and let $\rho_i$ be the affordability parameter of
    $w_{i+1}$.
    
    For a nonempty set $D$ of unfunded projects, put $c_D=\cost(D)$ and define
    \[
    \phi_i(D)=
    \min\{\rho\ge0:
    {\textstyle\sum_{v\in S(D)}}\min(b_v^i,\rho c_D)\ge c_D\},
    \]
    with value $\infty$ if $D$ is not affordable. Thus, $\phi_i(D)$ is precisely
    the affordability parameter of the merged coalition $D$ at balances $b^i$.
    
    The ICE is not stable if and only if, for some
    $i\in\{0,\ldots,k-1\}$ and some nonempty set $D$ of unfunded projects,
    \begin{equation}\label{eq:mescost-structured-threshold2}
    \hspace{-0.2cm}
    \phi_i(D)<\rho_i
    \quad\text{or}\quad
    \bigl(\phi_i(D)=\rho_i
    \ \text{and}\ 
    \best(D)\succ w_{i+1}\bigr).
    \end{equation}
    For the forward direction, consider the first round in which the merged
    coalition is selected. Conversely, if
    \eqref{eq:mescost-structured-threshold2} holds, then the merged coalition is
    selected no later than round $i+1$. It is either selected earlier, or the
    first $i$ rounds remain unchanged and it defeats $w_{i+1}$ in round $i+1$.
    
    We first give two useful observations. For a supporter set $U$ and a coalition
    cost $C>0$, define
    \[
    \phi_i(U,C)=
    \min\{\rho\ge0:
    {\textstyle\sum_{v\in U}}\min(b_v^i,\rho C)\ge C\},
    \]
    again using value $\infty$ when the coalition is not affordable, and let
    $H_{i,U}(C)=\sum_{v\in U}\min(b_v^i,\rho_i C)$. Then
    \[
    \phi_i(U,C)\le\rho_i
    \quad\Longleftrightarrow\quad
    H_{i,U}(C)\ge C.
    \]
    Moreover, $\phi_i(U,C)<\rho_i$ if and only if either
    $H_{i,U}(C)>C$, or $H_{i,U}(C)=C$ and
    $b_v^i<\rho_i C$ for every $v\in U$.
    In the latter case, every supporter is strictly capped at $\rho_i$, so the
    parameter can be decreased slightly without changing the total payment. If
    some supporter is not strictly capped, decreasing $\rho_i$ makes the total
    payment smaller than $C$.
    
    The affordability parameter is also monotone in the coalition cost. Dividing
    the affordability condition by $C$ yields
    \[
    \phi_i(U,C)=
    \min\{\rho\ge0:
    {\textstyle\sum_{v\in U}}\min(b_v^i/C,\rho)\ge1\}.
    \]
    Hence, if $0<C'\le C$, then $\phi_i(U,C')\le\phi_i(U,C)$.
    Consequently, whenever a realization of a supporter set is successful, any
    cheaper realization with the same tie-breaking status is also successful.
    It is therefore sufficient to retain the cheapest relevant local project of
    each tie-breaking type.
    
    As above, represent the distinct approval sets by a laminar forest
    $\mathcal L$. For every node $u$, use $A_u$, $n_u$, $\mathrm{Ch}(u)$, and
    $\mathrm{Loc}(u)$ as in the \basicAV{} part, and add the same dummy
    root $r$.
    
    All voters with the same approval set have identical balances throughout the
    ICE run. Let $y_u^i$ be their common balance at the beginning of round $i+1$.
    Fix a round $i$ and a possible total coalition cost $C\le\budget$. Define
    $q_u^i(C)=n_u\min(y_u^i,\rho_i C)$, which is the total contribution at
    threshold $\rho_i$ of the voters with approval set $A_u$, provided that the
    coalition contains a project in the subtree rooted at $u$. Also, let
    $\theta_u^i(C)$ hold exactly when $y_u^i<\rho_i C$. Thus,
    $\theta_u^i(C)$ holds exactly when these voters are strictly capped at the
    threshold.
    
    For every node $u$, including $r$, define $d_u^0(i)$ and $d_u^1(i)$ exactly
    as in the \basicAV{} part. By the monotonicity observation, retaining the
    cheapest project of each type is sufficient.
    
    For each node $u$, exact cost $z\le C$, and
    $\alpha,\sigma\in\{0,1\}$, let $F_u^{\alpha,\sigma}[z]$ be the maximum
    threshold contribution obtainable from voters whose approval sets correspond
    to nodes in the subtree rooted at $u$. The state $\alpha=1$ means that some
    project is chosen in this subtree, and $\sigma=1$ means that some chosen
    project is preferred to $w_{i+1}$.
    
    The local possibilities are again to choose no project from
    $\mathrm{Loc}(u)$, to choose a project of cost $d_u^0(i)$, or to choose a
    project of cost $d_u^1(i)$. Combine these possibilities with the children
    tables by exact-cost knapsack convolution, joining the Boolean states by
    disjunction. After all children have been processed, add $q_u^i(C)$ to every
    entry with $\alpha=1$.
    
    In parallel, compute tables $R_u^\alpha[z]$ that use only projects not
    preferred to $w_{i+1}$ and require every covered voter to be strictly capped.
    The recurrence is the same, except that an entry with $\alpha=1$ is feasible
    at node $u$ only when $\theta_u^i(C)$ holds; in that case, add $q_u^i(C)$.
    
    At the dummy root, set $q_r^i(C)=0$ and
    $\theta_r^i(C)=\text{true}$. For the fixed values of $i$ and $C$, a valid
    deviation of total cost $C$ exists exactly when
    $F_r^{1,1}[C]\ge C$, or $F_r^{1,0}[C]>C$, or $R_r^1[C]\ge C$.
    The first condition covers deviations that win by tie-breaking, the second
    covers deviations whose affordability parameter is smaller because
    the threshold contribution exceeds their cost, and the third covers the
    remaining strict-inequality case in which all supporters are capped.
    
    For fixed $i$ and $C$, the tree-knapsack computation takes
    $O((|P|+|V|)C^2)$ time. Summing over all $C\le\budget$ gives
    $O((|P|+|V|)\budget^3)$ time per round and
    $O(k(|P|+|V|)\budget^3)$ time overall.
\end{proof}

Importantly, the algorithms in Theorem~\ref{thm:ICSStructured} have
running time that is pseudo-polynomial in~$\budget$, and hence
polynomial whenever the costs and~$\budget$ are polynomially bounded.

\subsection{Possible and Necessary Funding}\label{sec:possible-necessary-funding}

\noindent
We also analyze whether a given coalition of projects can be funded in \emph{some} coalitional election.

\begin{table}[htbp]
	\centering
	\begin{tabular}{lp{6.2cm}}
		\toprule
	 \multicolumn{2}{c}{\textsc{Possible Funding}} \\
		\midrule
{\small{\textbf{Input:}}} & Election $E=(P,V, \budget)$, voting rule $f$, and coalition $\mathcal{P}^* \subseteq P$. \\
{\small{\textbf{Question:}}} & Is there a coalitional election $E_{\mathcal{P}}$ in which the coalition $\mathcal{P}^*$ is funded? \\
\bottomrule
	\end{tabular}
\end{table}

\noindent
Finally, we consider the question whether a coalition is funded in \emph{every} coalitional election.

\begin{table}[htbp]
	\centering
	\begin{tabular}{lp{6.2cm}}
		\toprule
	 \multicolumn{2}{c}{\textsc{Necessary Funding}} \\
		\midrule
{\small{\textbf{Input:}}} & Election $E=(P,V, \budget)$, voting rule $f$, and coalition $\mathcal{P}^* \subseteq P$. \\
{\small{\textbf{Question:}}} & Is $\mathcal{P}^*$ funded in every coalitional election $E_{\mathcal{P}}$ that includes $\mathcal{P}^*$? \\
\bottomrule
	\end{tabular}
\end{table}

Even though each of our voting rules guarantees the existence of a stable coalitional election, deciding whether a particular coalition can be funded (or must be funded) can still be computationally hard.

\begin{proposition}\label{result:possibleWinner}
\textsc{Possible Funding} is NP-complete for \basicAV{} and \MesCost{}.
\end{proposition}

\begin{proof}
Membership in NP is immediate: a certificate is a coalitional election
containing the designated coalition, and the outcomes of \basicAV{} and
\MesCost{} can be computed in polynomial time.

For NP-hardness, we reduce from \textsc{Exact Cover by 3-Sets} (X3C)
\citep{garey1979computers}. Let $(X,\mathcal S)$ be an X3C instance with
$|X|=3t$. We use a complete compatibility graph.

For each $x\in X$, create an element voter $v_x$, and add one voter $v_e$.
For every set $s\in\mathcal S$, create a set project $p_s$ of cost $3$,
approved by exactly the voters $\{v_x:x\in s\}$. Add three further projects:
a helper project $r$ of cost $\nicefrac{1}{2}$ approved only by $v_e$, a
designated project $p^+$ of cost $\nicefrac{1}{2}$ approved by all voters,
and a blocking project $q$ of cost $3t+1$ approved by all voters. Set
$\budget=3t+1$ and use a tie-breaking order with
\[
r\succ q\succ p^+,
\]
while the positions of the set projects are immaterial. The designated
coalition is the singleton $\{p^+\}$.

Suppose first that $\mathcal S^*\subseteq\mathcal S$ is an exact cover.
Form the coalition
\[
D=\{r\}\cup\{p_s:s\in\mathcal S^*\}.
\]
It has cost $3t+\nicefrac{1}{2}$ and is supported by all $3t+1$ voters.
Under \basicAV{}, it ties $q$ and $p^+$ in approval score and wins by
tie-breaking. Under \MesCost{}, every voter initially has balance $1$, and
each of $D$, $q$, and $p^+$ has affordability parameter
$\nicefrac{1}{3t+1}$; again, $D$ wins by tie-breaking. After $D$ is funded,
the remaining budget is $\nicefrac{1}{2}$. Moreover, under \MesCost{}, every
voter has remaining balance $\nicefrac{1}{2(3t+1)}$, whose total is
$\nicefrac{1}{2}$. Hence $\{p^+\}$ is funded under both rules.

Conversely, suppose that $\{p^+\}$ is funded in some coalitional election.
If no coalition is selected before $q$, then $q$ is selected before $p^+$
and exhausts the budget; under \MesCost{}, it also exhausts every voter's
balance. Thus, the first selected coalition must be selected before $q$. Such a coalition
cannot contain $q$, since every other project has positive cost and
$\cost(q)=\budget$, and it cannot contain $p^+$ because $\{p^+\}$ must appear
as the designated singleton coalition. To tie or beat $q$ under \basicAV{}, the coalition must be supported by
all voters. The same is true under \MesCost{}: at the initial equal balances,
any affordable coalition with $s$ supporters has affordability parameter
$\nicefrac{1}{s}$, so a parameter at most $\nicefrac{1}{3t+1}$ requires
$s=3t+1$. It must therefore
contain $r$ and set projects covering all elements of $X$. Feasibility
allows at most $t$ set projects, so these projects form an exact cover.
Therefore, $\{p^+\}$ is possibly funded if and only if the X3C instance is
positive.
\end{proof}

\begin{proposition}\label{result:neccWinner}
\textsc{Necessary Funding} is coNP-complete for \basicAV{} and \MesCost{}.
\end{proposition}

\begin{proof}
Membership in coNP is immediate: a certificate that the designated coalition
is not necessarily funded is a coalitional election in which it is not
selected.

For coNP-hardness, reduce from the complement of X3C. Given an instance
$(X,\mathcal S)$ with $|X|=3t$, create one voter $v_x$ for each $x\in X$
and, for every $s\in\mathcal S$, a project $p_s$ of cost $3$, approved
exactly by the voters corresponding to the elements of $s$. Add a designated
project $q$ of cost $3t$, approved by all voters, set $\budget=3t$, use a
complete compatibility graph, and place every set project above $q$ in the
tie-breaking order. The designated coalition is the singleton $\{q\}$.

If an exact cover exists, merging its $t$ projects yields a coalition of cost
$3t$ supported by all voters. It ties $q$ under both rules and is selected
first by tie-breaking, exhausting the budget; hence $\{q\}$ is not funded.

Conversely, if no exact cover exists, every feasible coalition of set
projects has fewer than $3t$ supporters: otherwise its at most $t$ sets
would cover $X$ and form an exact cover. It therefore ranks below $q$ under
\basicAV{}. Under \MesCost{}, any affordable such coalition with $s<3t$
supporters has affordability parameter
$\nicefrac{1}{s}>\nicefrac{1}{3t}$. Thus $q$ is selected first in every
coalitional election containing $\{q\}$ and exhausts the budget. Hence
$\{q\}$ is necessarily funded exactly when the X3C instance is negative.
\end{proof}

For the problem of deciding
if the independent coalitional election is stable, note that hardness results
for this problem also imply hardness of a more general problem, where we ask if a given coalitional election is stable.
A straightforward approach is to test all feasible deviations and check whether any deviation is profitable.
This yields tractability whenever the number of feasible deviations is polynomially bounded.

\section{Price of Merging}

As project proposers may have incentives to merge their submissions, it is important to understand how such behavior affects the voters' welfare.
To quantify this effect, we follow the common approach of \emph{cost utilities}: A voter's utility is the total cost of funded projects that they approve.

\begin{definition}\label{def:sw}
Let $E_{\mathcal{P}}=(\mathcal{P},V,\budget)$ be a coalitional election, and let $W\subseteq \mathcal{P}$ be a feasible set of funded coalitions.
For a voter $v\in V$, we define $v$'s utility as:
\[
\textstyle
u_v(E_{\mathcal{P}},W)\;=\;\sum_{C\in W}\ \sum_{p\in C\cap A(v)} \cost(p).
\]
Then, we define the \emph{social welfare} of $W$ in $E_{\mathcal{P}}$ as 
\[
\textstyle SW_{E_{\mathcal{P}}}(W)\;=\;\sum_{v\in V} u_v(E_{\mathcal{P}},W).
\]
\end{definition}

We next define a measure comparing the welfare achieved under a given
coalitional election to that achieved under ICE.  We also examine how
merging affects the \emph{distribution} of benefits across voters,
using two standard proxies, namely the \emph{Chamberlin--Courant} (CC)
score and \emph{Nash welfare} (NW). The first measures how many
voters have at least one approved project funded, while the latter
measures social welfare adjusted to account for inequalities.

\begin{definition}\label{def:CCScore}
Let $E_{\mathcal{P}}=(\mathcal{P},V,\budget)$ be a coalitional election and let $W\subseteq \mathcal{P}$ be a feasible set of funded coalitions.
The \emph{Chamberlin--Courant score} of $W$ is
\[
\textstyle
\textit{CC}_{E_{\mathcal{P}}}(W)\;=\;\bigl|\{\,v\in V \mid A(v)\cap \bigcup_{C\in W} C \neq \emptyset\,\}\bigr|.
\]
The \emph{Nash welfare} of $W$ is
 \[
\textstyle
\textit{NW}_{E_{\mathcal{P}}}(W)
\;=\;
\sum_{v\in V \,:\, u_v(E_{\mathcal{P}},W)>0}\ln\bigl(u_v(E_{\mathcal{P}},W)\bigr).
\]
\end{definition}

We next define the price of merging (PoM) for each of these measures
by comparing the outcome under a given coalitional election with the
outcome under ICE.

\begin{definition}\label{def:pom}
  Let $E$ be a PB election, let $f$ be a voting rule, let
  $E_{\mathcal{P}}$ be a coalitional election for $E$, and let
  $\mathbf{M}$ be one of the welfare measures $SW$, $CC$, or $NW$.
  Let $E_{\mathcal{P}^*}$ denote the independent coalitional election.  We let
  $\textstyle
  x=\mathbf{M}_{E_{\mathcal{P}^*}}\!\bigl(f(E_{\mathcal{P}^*})\bigr)$
  and
  $\textstyle
  y=\mathbf{M}_{E_{\mathcal{P}}}\!\bigl(f(E_{\mathcal{P}})\bigr)$.
  Then the \emph{price of merging} is:
\[
\textstyle
\text{PoM}(E,f,E_{\mathcal{P}})\;=\;
\begin{cases}
\dfrac{x-y}{|\min(x,y)|}, & \text{if }\min(x,y)\neq 0,\\[0.7em]
0, & \text{otherwise.}
\end{cases}
\]
\end{definition}

If $\min(x,y)\neq 0$, positive values indicate welfare loss due to merging (i.e., $y<x$), while negative values mean welfare gains.
When the underlying measure is $SW$, $CC$, or $NW$, we write
$\text{PoM}_{SW}$, $\text{PoM}_{CC}$, and $\text{PoM}_{NW}$, respectively.

\begin{proposition}\label{prop:basicAVPoMCOST}
For \basicAV{} and \MesCost{}, the price of merging can be arbitrarily large or arbitrarily small.
\end{proposition}



\begin{proof}
In all constructions below, the compatibility graph is assumed to be complete.

\paragraph{Social Welfare.}
We first show that $\text{PoM}_{SW}$ can be arbitrarily large for both rules.
Consider an election with projects $P=\{p_1,p_2,p_3\}$, budget $\budget=1$, and two voters $V=\{v_1,v_2\}$ with
$A(v_1)=\{p_1,p_2\}$ and $A(v_2)=\{p_1,p_3\}$.
Let $\cost(p_1)=1$ and $\cost(p_2)=\cost(p_3)=\epsilon$, where $0<\epsilon\leq \nicefrac{1}{2}$, and fix a tie-breaking order $p_2 \succ p_3 \succ p_1$.

In the independent coalitional election, both rules select $\{p_1\}$.
Under \basicAV{}, it has the largest support; under \MesCost{}, its
affordability parameter is $\nicefrac{1}{2}$, whereas those of $p_2$ and
$p_3$ are $1$. It then exhausts the budget.
Now consider the coalitional election $\mathcal{P}=\bigl\{\{p_1\},\{p_2,p_3\}\bigr\}$.
Both rules select the coalition $\{p_2,p_3\}$. It has the same support
as $p_1$, is feasible because $2\epsilon\le1$, and, under \MesCost{}, has
the same affordability parameter $\nicefrac{1}{2}$. It wins the tie by the
inherited tie-breaking order.

Under $E_{\mathcal{P}^*}$, the welfare is 
$
x=SW_{E_{\mathcal{P}^*}}(\{p_1\}) = 2$, 
whereas under $E_{\mathcal{P}}$, the welfare is 
\[
y=SW_{E_{\mathcal{P}}}(\{\{p_2,p_3\}\}) = 2\epsilon.
\]
Hence, 
\[
\textstyle
\text{PoM}_{SW}(E,f,E_{\mathcal{P}})
=
\frac{2-2\epsilon}{2\epsilon}
=
\frac{1}{\epsilon}-1,
\]
which tends to $+\infty$ as $\epsilon\to 0$.

\smallskip
We now show that $\text{PoM}_{SW}$ can be arbitrarily small (i.e., arbitrarily negative).

\paragraph{\basicAV{}}
Let $P=\{p_1,p_2,p_3,p_4\}$ and $\budget=1$.
Fix an integer $\gamma>2$, let $\epsilon=\gamma^{-2}$, and let $V=\{v_1,\dots,v_\gamma\}$.
Assume the approval sets are such that

$S(p_1)=\{v_1,\dots,v_{\gamma-1}\},\;
S(p_2)=\{v_\gamma\},\;
S(p_3)=V,\;
S(p_4)=\{v_1,v_2\}.
$
Let costs be $\cost(p_1)=1-\epsilon$, $\cost(p_2)=\epsilon$, $\cost(p_3)=3\epsilon$, and $\cost(p_4)=1-3\epsilon$.
Assume tie-breaking order $p_1 \succ p_2 \succ p_3 \succ p_4$.

In the independent coalitional election, \basicAV{} funds $\{p_3,p_4\}$ (feasible with total cost $1$), yielding
\[
x=SW_{E_{\mathcal{P}^*}}(\{p_3,p_4\})
=\gamma\cdot 3\epsilon \;+\; 2\cdot(1-3\epsilon)
=2+(3\gamma-6)\epsilon.
\]
Now consider the coalitional election $\mathcal{P}=\bigl\{\{p_1,p_2\},\{p_3\},\{p_4\}\bigr\}$.
The coalition $\{p_1,p_2\}$ and $p_3$ both have $\gamma$ approvals, and the coalition is preferred by tie-breaking.
Thus \basicAV{} funds $\{\{p_1,p_2\}\}$ and
\[
y=SW_{E_{\mathcal{P}}}(\{\{p_1,p_2\}\})
=(\gamma-1)\cdot(1-\epsilon)+1\cdot \epsilon
=\gamma-1-(\gamma-2)\epsilon.
\]
Since $\epsilon=\gamma^{-2}$, we have
$x\to 2$
and
$y\to\infty$
as $\gamma\to\infty$.
Hence $\text{PoM}_{SW}(E,f,E_{\mathcal{P}})\to -\infty$.

\paragraph{\MesCost{}.}
Consider $P=\{p_1,p_2,p_3\}$, budget $\budget=1$, and $n>2$ voters $V=\{v_1,\dots,v_n\}$.
Let $\epsilon=\nicefrac{1}{2n}$ and let
$\cost(p_1)=1-\epsilon$,
$\cost(p_2)=\epsilon$,
$\cost(p_3)=\frac{2}{n}$.
Assume
$S(p_1)=\{v_1,\dots,v_{n-1}\}$,
$S(p_2)=\{v_n\}$,
$S(p_3)=\{v_{n-1},v_n\}$.

In the independent coalitional election, \MesCost{} cannot fund $p_1$
because its supporters cannot cover its cost. Project $p_3$ has affordability
parameter $\nicefrac{1}{2}$, whereas $p_2$ has parameter $1$, so the rule
selects $p_3$ and then stops because no remaining project is affordable.
Thus the funded set is $\{p_3\}$ and
\[
x=SW_{E_{\mathcal{P}^*}}(\{p_3\}) = 2\cdot \frac{2}{n}=\frac{4}{n}.
\]

Now merge $p_1$ and $p_2$ into a single coalition of cost $1$ supported by all voters.
Then \MesCost{} funds this merged project, yielding
\[
y=SW_{E_{\mathcal{P}}}(\{\{p_1,p_2\}\})
=(n-1)(1-\epsilon)+\epsilon.
\]
Therefore,
\[
\text{PoM}_{SW}(E,f,E_{\mathcal{P}})
=
\frac{\frac{4}{n}-\bigl((n-1)(1-\epsilon)+\epsilon\bigr)}
{\frac{4}{n}},
\]
which tends to $-\infty$ as $n\to\infty$.

\paragraph{Chamberlin--Courant score.}
We next show that $\text{PoM}_{CC}$ can be arbitrarily large or arbitrarily small.

\smallskip
\emph{Arbitrarily large values for \basicAV{}.}
Fix an integer $k\geq 2$, let $m=k+1$, and set $\budget=m$.
Let $G_1,\dots,G_m$ be pairwise disjoint voter groups of size~$k$, and let
$h_1,\dots,h_m$ be another $m$ voters.
For every $i\in[m]$, create projects $q_i$ and $r_i$ with
\[
S(q_i)=G_i,\quad
S(r_i)=\{h_i\},\quad
\cost(q_i)=\cost(r_i)=1.
\]

In the independent coalitional election, \basicAV{} selects all projects
$q_1,\dots,q_m$, yielding
\[
x=CC_{E_{\mathcal{P}^*}}(\{q_1,\dots,q_m\})=mk.
\]
Now merge $r_1,\dots,r_m$ into one coalition.
It has support $m=k+1>k$, costs $\budget$, and is therefore selected first.
Thus
\[
y=CC_{E_{\mathcal{P}}}(\{\{r_1,\dots,r_m\}\})=m.
\]
Consequently,
\[
\text{PoM}_{CC}
=
\frac{mk-m}{m}
=
k-1,
\]
which tends to $+\infty$ as $k\to\infty$.

\smallskip
\emph{Arbitrarily small values for \basicAV{}.}
Fix $m>2$ and set $\budget=m$.
Create one project $p$ of cost $m$ supported by two voters, and projects
$r_1,\dots,r_m$, each of cost~$1$ and supported by a distinct voter not supporting $p$.
In the independent coalitional election, \basicAV{} selects $p$, yielding
\[
x=CC_{E_{\mathcal{P}^*}}(\{p\})=2.
\]
After merging $r_1,\dots,r_m$, the resulting coalition has support~$m>2$ and cost~$\budget$, so it is selected instead.
Thus
\[
y=CC_{E_{\mathcal{P}}}(\{\{r_1,\dots,r_m\}\})=m.
\]
Therefore,
\[
\text{PoM}_{CC}
=
\frac{2-m}{2},
\]
which tends to $-\infty$ as $m\to\infty$.

\smallskip
\emph{Arbitrarily large values for \MesCost{}.}
Fix an integer $k\geq 2$, let $m=k+1$, and set
\[
\budget=km.
\]

Partition the voters into groups $G_1,\dots,G_m$ of size~$k$, and choose one distinguished voter $h_i\in G_i$ for each $i$.
For every $i\in[m]$, create projects $q_i$ and $r_i$ with
\[
S(q_i)=G_i,\
S(r_i)=\{h_i\},\
\cost(q_i)=k,\
\cost(r_i)=1.
\]

Each voter has initial endowment~$1$.
In the independent coalitional election, every $q_i$ is
$\nicefrac{1}{k}$-affordable, while every $r_i$ is $1$-affordable.
Thus \MesCost{} funds all $q_i$'s, yielding
\[
x=CC_{E_{\mathcal{P}^*}}(\{q_1,\dots,q_m\})=mk.
\]
Now merge all $r_i$'s into one coalition.
The merged coalition has support~$m$, cost~$m$, and is
$\nicefrac{1}{m}$-affordable.
Since $m=k+1$, it is selected before any $q_i$.
Afterwards, each distinguished voter $h_i$ has exhausted their endowment, so no $q_i$ remains affordable.
Thus
\[
y=CC_{E_{\mathcal{P}}}(\{\{r_1,\dots,r_m\}\})=m.
\]
Therefore,
\[
\text{PoM}_{CC}
=
\frac{mk-m}{m}
=
k-1,
\]
which tends to $+\infty$ as $k\to\infty$.

\smallskip
\emph{Arbitrarily small values for \MesCost{}.}
Let $n>2$, set $\budget=2n$, and consider projects $p_1,p_2,p_3$ with

$
\cost(p_1)=2n-1,
\cost(p_2)=1,
\cost(p_3)=4$, 
and 
$S(p_1)=\{v_1,\dots,v_{n-1}\},
S(p_2)=\{v_n\},
S(p_3)=\{v_{n-1},v_n\}$.

In the independent coalitional election, $p_1$ is not affordable, while $p_3$ is
$\nicefrac{1}{2}$-affordable and $p_2$ is $1$-affordable.
Thus \MesCost{} funds $p_3$, yielding
\[
x=CC_{E_{\mathcal{P}^*}}(\{p_3\})=2.
\]

Now merge $p_1$ and $p_2$ into one coalition.
This coalition has cost $2n$, is supported by all voters, and is
$\nicefrac{1}{n}$-affordable.
Thus it is funded, yielding
\[
y=CC_{E_{\mathcal{P}}}(\{\{p_1,p_2\}\})=n.
\]
Therefore,
\[
\text{PoM}_{CC}
=
\frac{2-n}{2},
\]
which tends to $-\infty$ as $n\to\infty$.

\paragraph{Nash welfare.}
Finally, we show that $\text{PoM}_{NW}$ can be arbitrarily large or arbitrarily small.

\smallskip
\emph{Arbitrarily large values for both rules.}
Fix $0<\epsilon\leq 1$ and consider projects $P=\{p_1,p_2,p_3\}$ with budget $\budget=4$.
There are two voters $v_1,v_2$ with
\[
A(v_1)=\{p_1,p_2\},
\qquad
A(v_2)=\{p_1,p_3\}.
\]
Let
\[
\cost(p_1)=4,
\qquad
\cost(p_2)=\cost(p_3)=1+\epsilon,
\]
and assume a tie-breaking order $p_2 \succ p_3 \succ p_1$.

In the independent coalitional election, both \basicAV{} and \MesCost{} select $\{p_1\}$.
Under \MesCost{}, $p_1$ is $\nicefrac{1}{2}$-affordable, whereas $p_2$ and $p_3$ are $1$-affordable.
Hence
\[
x=NW_{E_{\mathcal{P}^*}}(\{p_1\})=2\ln 4.
\]

Now consider the coalitional election
\[
\mathcal{P}=\bigl\{\{p_1\},\{p_2,p_3\}\bigr\}.
\]
The coalition $\{p_2,p_3\}$ has the same approval support as $p_1$ and is preferred by tie-breaking.
Moreover, under \MesCost{}, both $p_1$ and $\{p_2,p_3\}$ are
$\nicefrac{1}{2}$-affordable.
Thus both rules select $\{p_2,p_3\}$, yielding
\[
y=NW_{E_{\mathcal{P}}}(\{\{p_2,p_3\}\})
=
2\ln(1+\epsilon).
\]
Therefore,
\[
\text{PoM}_{NW}
=
\frac{2\ln 4-2\ln(1+\epsilon)}{2\ln(1+\epsilon)},
\]
which tends to $+\infty$ as $\epsilon\to 0$.

\smallskip
\emph{Arbitrarily small values for \basicAV{}.}
Let $P=\{p_1,p_2,p_3,p_4\}$ and fix an integer $\gamma>2$.
Set
\[
\epsilon=\gamma^{-2},
\qquad
\budget=2+\epsilon.
\]
Let $V=\{v_1,\dots,v_\gamma\}$, and assume

$S(p_1)=\{v_1,\dots,v_{\gamma-1}\}, 
S(p_2)=\{v_\gamma\}, 
S(p_3)=V, 
S(p_4)=\{v_1,v_2\}$.
Let
$
\cost(p_1)=2,\qquad
\cost(p_2)=\epsilon,
\cost(p_3)=1+\epsilon, 
\cost(p_4)=1$,
and assume that tie-breaking favors the coalition $\{p_1,p_2\}$ over $p_3$.

In the independent coalitional election, \basicAV{} selects $p_3$ first and then $p_4$, yielding
\[
x
=
NW_{E_{\mathcal{P}^*}}(\{p_3,p_4\})
=
2\ln(2+\epsilon)
+
(\gamma-2)\ln(1+\epsilon).
\]
Now consider
\[
\mathcal{P}
=
\bigl\{\{p_1,p_2\},\{p_3\},\{p_4\}\bigr\}.
\]
The coalition $\{p_1,p_2\}$ and $p_3$ both have $\gamma$ approvals, and the coalition is preferred by tie-breaking.
Thus \basicAV{} funds $\{\{p_1,p_2\}\}$ and
\[
y
=
NW_{E_{\mathcal{P}}}(\{\{p_1,p_2\}\})
=
(\gamma-1)\ln 2+\ln\epsilon.
\]
Since $\epsilon=\gamma^{-2}$, we have
\[
x\to 2\ln 2
\qquad\text{and}\qquad
y=(\gamma-1)\ln 2-2\ln\gamma\to\infty.
\]
Hence
\[
\text{PoM}_{NW}\to -\infty.
\]

\smallskip
\emph{Arbitrarily small values for \MesCost{}.}
Let $n>2$, set $\budget=2n$, and consider projects $p_1,p_2,p_3$ with
\[
\cost(p_1)=2n-1,\qquad
\cost(p_2)=1,\qquad
\cost(p_3)=4,
\]
and 
$S(p_1)=\{v_1,\dots,v_{n-1}\},\qquad
S(p_2)=\{v_n\},\qquad
S(p_3)=\{v_{n-1},v_n\}$.
In the independent coalitional election, $p_1$ is not affordable, while $p_3$ is
$\nicefrac{1}{2}$-affordable and $p_2$ is $1$-affordable.
Thus \MesCost{} funds $p_3$, yielding
\[
x=NW_{E_{\mathcal{P}^*}}(\{p_3\})=2\ln 4.
\]

Now merge $p_1$ and $p_2$ into one coalition.
This coalition has cost $2n$, is supported by all voters, and is
$\nicefrac{1}{n}$-affordable.
Thus it is funded, yielding
\[
y=NW_{E_{\mathcal{P}}}(\{\{p_1,p_2\}\})
=
(n-1)\ln(2n-1).
\]
Therefore,
\[
\text{PoM}_{NW}
=
\frac{2\ln 4-(n-1)\ln(2n-1)}{2\ln 4}
\to -\infty.
\]
\end{proof}

\section{Experimental Analysis}\label{sec:experiments}

We examine the stability of \basicAV{} and \MesCost{} on real-world PB data from \textsc{Pabulib} \cite{faliszewski2023participatory}. 
We computed outcomes of \basicAV{} and \MesCost{} across 702 approval-based 
instances in \textsc{Pabulib} with at most 20 projects (data collected in July~2026).
We impose this restriction as checking stability is not tractable for large instances.

\subsection{\texorpdfstring{$\boldsymbol\beta$}{beta}-Compatibility Graph}\label{sec:beta-compat}
To instantiate the compatibility graph on real data, we generate edges based on the degree of overlap in support between projects.
The intuition is that coalitions should represent cohesive proposals; we use supporter overlap as a proxy for how naturally two projects fit together.

Fix $\beta\in[0,1]$ and a PB election $(P,V,\budget)$.
For projects $p_i,p_j\in P$, we say that $p_i$ and $p_j$ are \emph{$\beta$-compatible} if
$\frac{|S(p_i)\cap S(p_j)|}{|S(p_i)\cup S(p_j)|}\ \ge\ \beta$.
Equivalently, $\beta$ lower-bounds the Jaccard similarity of the two supporter sets, comparing the voters who support both projects to those who support at least one. Thus, increasing $\beta$ makes compatibility stricter.

\begin{definition}\label{def:beta-compat}
For an election $(P,V,\budget)$, the \emph{$\beta$-compatibility graph} is the graph $G=(P,\mathcal{R})$ where
$\{p_i,p_j\}\in\mathcal{R}$ if and only if $p_i$ and $p_j$ are $\beta$-compatible.
\end{definition}

Before using this natural class of compatibility graphs in our experiments, we show that $\beta$-compatibility cannot ensure stability of independent coalitional elections, unless the elections include an unusually small number of projects. Importantly, this observation shows that non-trivial strategic merging of the projects can occur in instances with $\beta$-compatibility graphs even with high values of~$\beta$. 

\begin{proposition}\label{thm:beta-tight-voters}
Fix $F\in\{\basicAV{},\MesCost{}\}$ and let $n=|V|\ge 2$ and $m=|P|\ge 3$.
Then $\beta>1-\frac1n$ guarantees stability of the ICE with respect to the $\beta$-compatibility graph, and this bound is tight: For every $\beta\le 1-\frac1n$, there is a PB election with $n$ voters and $m$ projects with unstable ICE.
\end{proposition}

\begin{proof}
We prove the guarantee and the matching example separately.

\smallskip
\noindent
\emph{Guarantee.}
Let $p_i,p_j$ be two projects with distinct supporter sets.  Then
\[
\frac{|S(p_i)\cap S(p_j)|}{|S(p_i)\cup S(p_j)|}
=
1-\frac{|S(p_i)\triangle S(p_j)|}{|S(p_i)\cup S(p_j)|}
\le 1-\frac1n,
\]
because the symmetric difference is nonempty and the union has size at most
$n$.  Thus, when $\beta>1-\frac1n$, adjacent projects must have identical supporter
sets.  Every connected coalition in the $\beta$-compatibility graph therefore consists of projects with one common supporter set $S$.

Assume such a coalition $D$ is a valid deviation.  Let $p^\star\in D$ be the best project in $D$ under $\succ$.  Then $S(D)=S(p^\star)=S$, $\cost(p^\star)\le \cost(D)$, and $D$
inherits the tie-breaking position of $p^\star$.

Compare the ICE run with the run in which $D$ is merged.  Take the first round
in which one of the two runs selects either $D$ or a project from $D$.
Before that round the two runs are in the same state.  If $F=\basicAV{}$, then
whenever $D$ is feasible and selected, $p^\star$ is also feasible, has the same
approval score, and has the same tie-breaking priority.  Thus the ICE run would select $p^\star$, contradicting the fact that every
project in $D$ is unfunded under ICE.

Now let $F=\MesCost{}$.  At the common state, define
\[
A_S(x)=\sum_{v\in S}\min(b_v,x).
\]
If $D$ is $\rho$-affordable, then $A_S(\rho\cost(D))\ge \cost(D)$.  By
concavity of $A_S$ and $A_S(0)=0$,
\[
A_S(\rho\cost(p^\star))
\ge
\frac{\cost(p^\star)}{\cost(D)}\,A_S(\rho\cost(D))
\ge
\cost(p^\star).
\]
So $p^\star$ is also $\rho$-affordable.  Hence it is selected no later than
$D$, again contradicting the fact that $p^\star$ is unfunded under ICE.  Therefore the
ICE is stable.

\smallskip
\noindent
\emph{Tightness.}
Fix $\beta\le 1-\frac1n$ and let $V=\{v_1,\ldots,v_n\}$.  Consider three
projects $p_1,p_2,q$ with
\[
S(p_1)=V,\qquad
S(p_2)=V\setminus\{v_n\},\qquad
S(q)=V.
\]
Then $p_1$ and $p_2$ are adjacent because their Jaccard overlap is
$(n-1)/n=1-\frac1n\ge\beta$.  Let the tie-breaking order satisfy
\[
p_2\succ q\succ p_1.
\]

For \basicAV{}, set
\[
\cost(p_1)=\cost(p_2)=1,\qquad
\cost(q)=2,\qquad
\budget=2.
\]
Under the ICE, $q$ is funded by tie-breaking against $p_1$ and exhausts the
budget.  If $p_1$ and $p_2$ merge, the merged coalition has support $V$, cost
$2$, and tie-breaking position inherited from $p_2$, so it is funded instead of
$q$.

For \MesCost{}, set
\[
\cost(p_1)=\cost(p_2)=2,\qquad
\cost(q)=4,\qquad
\budget=4.
\]
Initially each voter has balance $4/n$.  We have
\[
\rho(p_1)=\rho(q)=\frac1n,
\qquad
\rho(p_2)=\frac1{n-1}.
\]
Thus $q$ is funded first under the ICE by tie-breaking against $p_1$, and
the budget is exhausted.  After merging $p_1$ and $p_2$, the coalition has support
$V$, cost $4$, affordability parameter $1/n$, and tie-breaking position
inherited from $p_2$.  It is therefore funded instead of $q$.

If $m>3$, add $m-3$ dummy projects, each with support $\{v_1\}$, cost equal to
the budget, and placed after $p_1,p_2,q$ in the tie-breaking order.  These projects are never selected before the projects used above and do not
affect the deviation.  This gives the required instance with exactly $m$ projects.
\end{proof}

\begin{proposition}\label{prop:beta-no-tie}
Let $F\in\{\basicAV{},\MesCost{}\}$, let $n=|V|\ge 8$, and let $m=|P|\ge 5$.
For every
$
\beta\le 1-\frac1{n-2}$,
there exists a PB election with $n$ voters and $m$ projects such that the ICE is not stable with respect to the $\beta$-compatibility graph, and the witnessing deviation uses no tie-breaking.
\end{proposition}
\begin{proof}
Let $V=X\cup\{a,b,c\}$ with $|X|=n-3$.  Consider five projects
$p_0,p_1,p_2,p_3,q$ with

\[
S(p_0)=X,\qquad
S(p_1)=X\cup\{a\},
\]
\[
S(p_2)=X\cup\{b\},\qquad
S(p_3)=X\cup\{c\},
\]

and
\[
S(q)=X\cup\{a,b\}.
\]
For each $i\in\{1,2,3\}$,
\[
\frac{|S(p_0)\cap S(p_i)|}{|S(p_0)\cup S(p_i)|}
=
\frac{n-3}{n-2}
=
1-\frac1{n-2}
\ge \beta.
\]
Hence $D=\{p_0,p_1,p_2,p_3\}$ is connected in the $\beta$-compatibility graph.

\smallskip
\noindent
\emph{Case \(F=\basicAV{}\).}
Set
\[
\cost(p_0)=\cost(p_1)=\cost(p_2)=\cost(p_3)=1,
\]
and $\cost(q)=n-1$ and $\budget=n-1$.

Under the ICE, $q$ is selected uniquely: its score is $n-1$, while every $p_i$
has score at most $n-2$.  The budget is then exhausted.  If the projects
in $D$ merge, the coalition has cost $4$ and support $V$, so its score is
$n>|S(q)|$.  Thus it is selected uniquely, without using tie-breaking.

\smallskip
\noindent
\emph{Case \(F=\MesCost{}\).}
Set
\[
\cost(p_0)=\cost(p_1)=\cost(p_2)=\cost(p_3)=2,
\]
and $\cost(q)=n-1$ and $\budget=n$.

Initially every voter has balance $1$.  The affordability parameters are
\[
\rho(q)=\frac1{n-1},
\qquad
\rho(p_0)=\frac1{n-3},
\]
and $\rho(p_i)=\frac1{n-2}$ for each $i\in\{1,2,3\}$.

Hence $q$ is selected uniquely under the ICE, and the remaining budget is $1$,
which is less than the cost of every project in $D$.  After merging $D$, the
coalition has support $V$ and cost $8$.  Since $n\ge 8$, it is affordable with
parameter $1/n$, which is strictly smaller than $\rho(q)$.  Thus it is selected uniquely, again without using tie-breaking.

If $m>5$, add $m-5$ dummy projects, each with support $\{a\}$, cost equal to
the budget, and placed last in the tie-breaking order.  They do not affect the
execution or the witnessing deviation.
\end{proof}

\begin{figure}[tbp]
    \centering
    \paperfigure[0.65\linewidth]{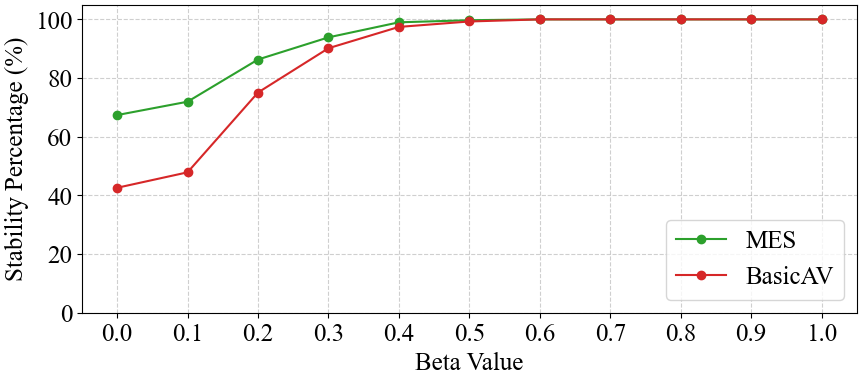}
    \caption{Stability of ICE. 
    Each data point shows the percentage of analyzed instances with stable ICE, for the $\beta$-compatibility graph with a given value of $\beta$.}
    \label{fig:StabilityPercentage}
\end{figure}

This result shows that $\beta$-compatibility restricts admissible
coalitions but does not by itself rule out strategic merging,
indicating that using $\beta$-compatibility graphs in the following
experiments is meaningful. Therefore, it demonstrates that using this class of graphs in experiments is not a direct methodological
error.

\subsection{ICE Stability}\label{sec:ExpStability}
Our first experiment investigates how often Pabulib elections are unstable.
Figure~\ref{fig:StabilityPercentage} reports the fraction of analyzed
elections for which ICE is stable as a function of $\beta$. Recall
that, by Proposition~\ref{thm:beta-tight-voters}, up to very large
values of $\beta$, our compatibility graphs do not necessarily entail
stability of ICE.  We observe that \MesCost{} yields a substantially
higher stability rate than \basicAV{} for small and moderate values of
$\beta$. This provides an additional argument for choosing \MesCost{}
over \basicAV{}~in practice, when merging projects is undesirable. 

As
a side comment, we mention that this desideratum is natural, but not
the only one possible; for example, some people view the fact that
project proposers need to meet, coordinate their actions, and hence
better understand each other, as sufficiently beneficial to outweigh
potential problems.

As expected, stability increases with $\beta$ for both rules. Indeed, for $\beta$ values above $\nicefrac{1}{2}$ both rules achieved full stability. This means that requiring larger overlap shrinks the set of feasible merges and thus reduces the scope for profitable deviations. 
The difference between \MesCost{} and \basicAV{} also narrows as $\beta$ grows, since the remaining potential merges are increasingly tight and therefore less likely to alter outcomes.

Overall, these results help distinguish worst-case vulnerability from typical behavior on the analyzed PB data.
Although \basicAV{} and \MesCost{} can both be unstable in principle, \MesCost{} makes the independent election more robust to plausible merging deviations.
Thus, the $\beta$-compatibility graph helps evaluate how often plausible merges lead to instability, and shows that this concern is weaker for \MesCost{}.

\subsection{Welfare Properties}\label{sec:exp-welfare}
Our second experiment studies how deviations from ICE affect welfare
and equality measures.  Recall from
Proposition~\ref{prop:basicAVPoMCOST} that for both \basicAV{} and
\MesCost{} the price of merging (PoM) with respect to social welfare
can be arbitrarily large in either direction; here we assess how
pronounced these effects are on real-life data.

For each instance, we enumerated all successful deviations with a single merging coalition (i.e., one connected set of projects that merges, while all other projects remain singleton coalitions), and computed the resulting PoM values.
This restriction ignores simultaneous merging by multiple coalitions.
We adopt it because the space of full partitions into coalitions is prohibitively large. At the same time, the election size we adopted is sufficient to capture the impact of a single coordinated group of proposers.

\begin{figure}[tbp]
    \centering
    \begin{subfigure}{0.48\columnwidth}
        \centering
        \paperfigure{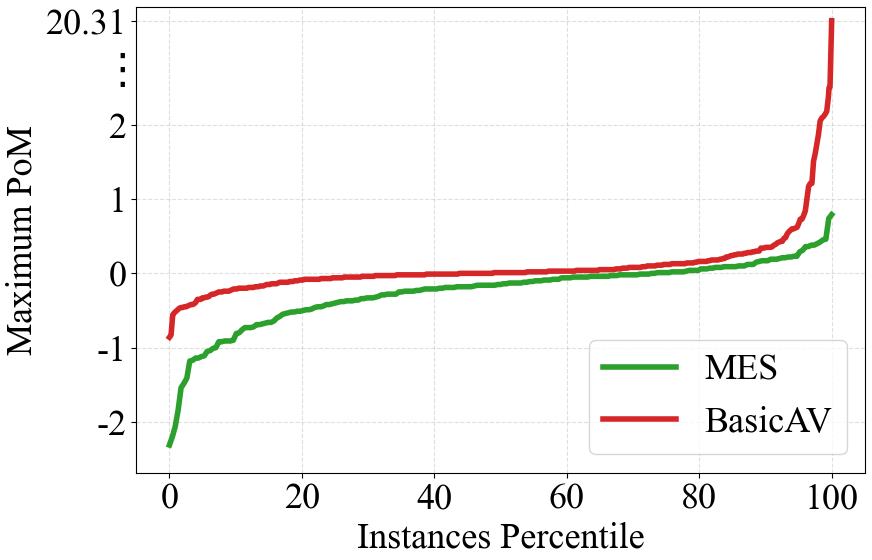}
        \caption{Maximum PoM for SW.}
    \end{subfigure}
    ~
    \hfill
    \begin{subfigure}{0.48\columnwidth}
        \centering
        \paperfigure{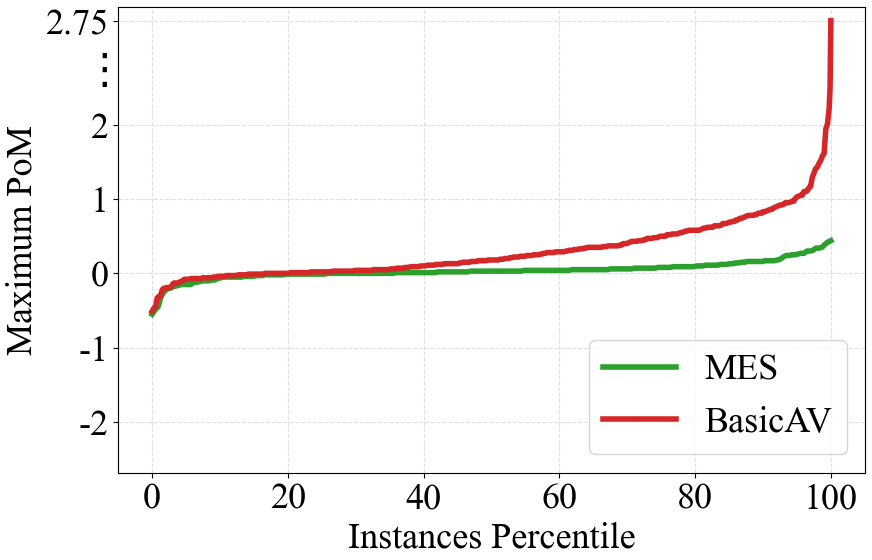}
        \caption{Maximum PoM for CC.}
    \end{subfigure}

    \vspace{1em}

    \begin{subfigure}{0.48\columnwidth}
        \centering
        \paperfigure{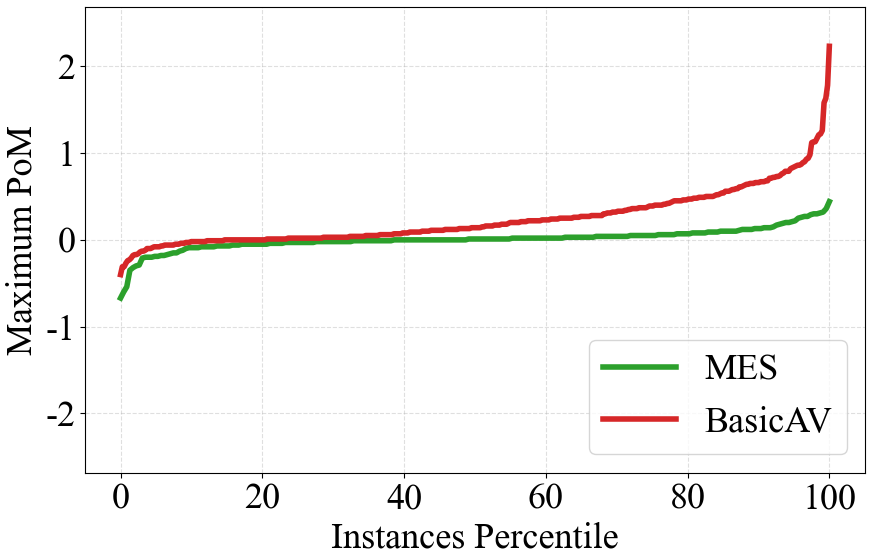}
        \caption{Maximum PoM for NW.}
    \end{subfigure}
    \hfill
    \begin{subfigure}{0.48\columnwidth}
        \centering
        \paperfigure{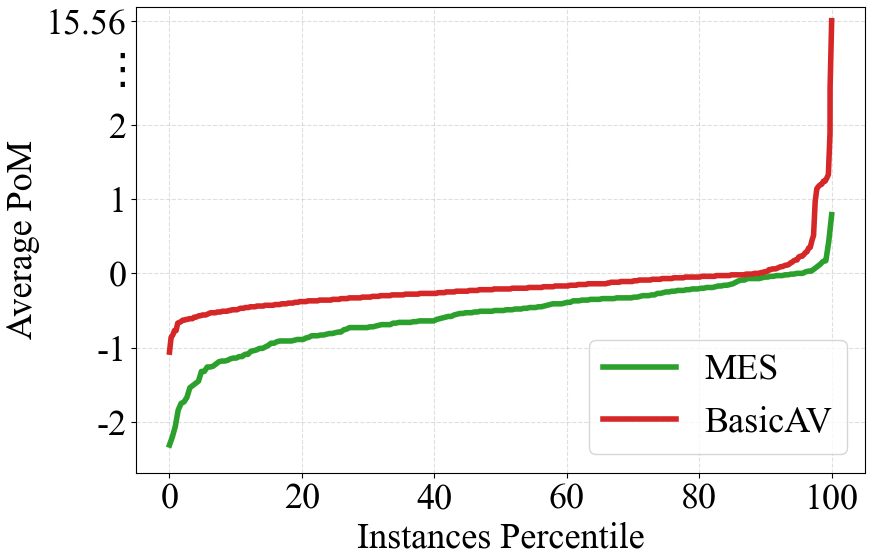}
        \caption{Average PoM for SW.}
    \end{subfigure}

    \caption{Maximum PoM across successful single-coalition deviations (with $\beta=0$), measured with respect to SW (top left), CC score (top right), and NW (bottom left).
    Average PoM across successful single-coalition deviations (with $\beta=0$), measured with respect to SW (bottom right).
    Instances are sorted increasingly by the plotted value and the indication on the x-axis for an instance $\mathcal{I}$ shows the percentage of instances with lower value than $\mathcal{I}$.
    Red curves correspond to \basicAV{} and green curves to \MesCost{}.}
   
    \label{fig:WelfareCCValues}
\end{figure}

\paragraph{Social Welfare.} Figure~\ref{fig:WelfareCCValues}(a) shows the \emph{maximum} PoM with respect to social welfare among all successful single-coalition deviations; instances are sorted by this value.
We see that the maximal welfare loss tends to be larger under \basicAV{} than under \MesCost{}, while for a non-negligible fraction of instances project merging increases SW under \MesCost{}.

\begin{figure}[htbp]
    \centering

    \begin{subfigure}{0.31\columnwidth}
        \centering
        \paperfigure{./figures/SW_Average_Price_of_Merging_beta_0.png}
        \caption{Average PoM for SW.}
    \end{subfigure}
    \hfill
    \begin{subfigure}{0.31\columnwidth}
        \centering
        \paperfigure{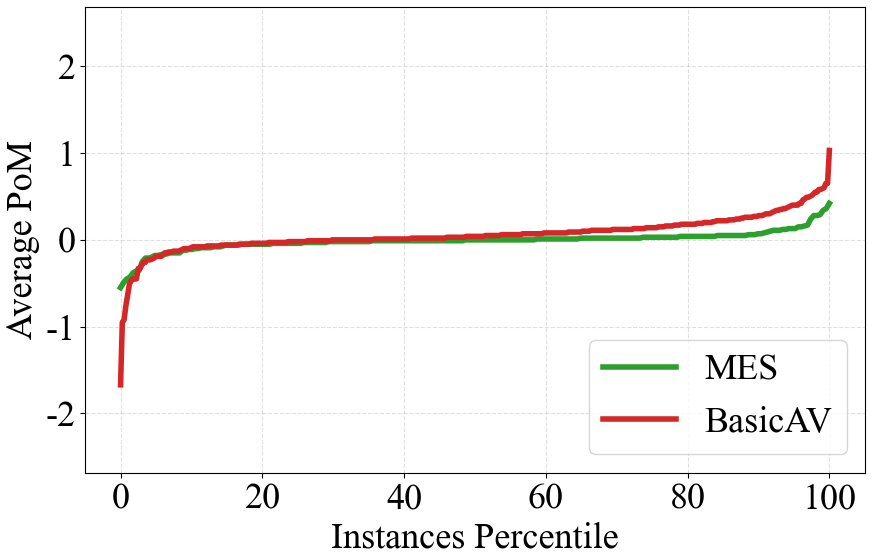}
        \caption{Average PoM for CC.}
    \end{subfigure}
    \hfill
    \begin{subfigure}{0.31\columnwidth}
        \centering
        \paperfigure{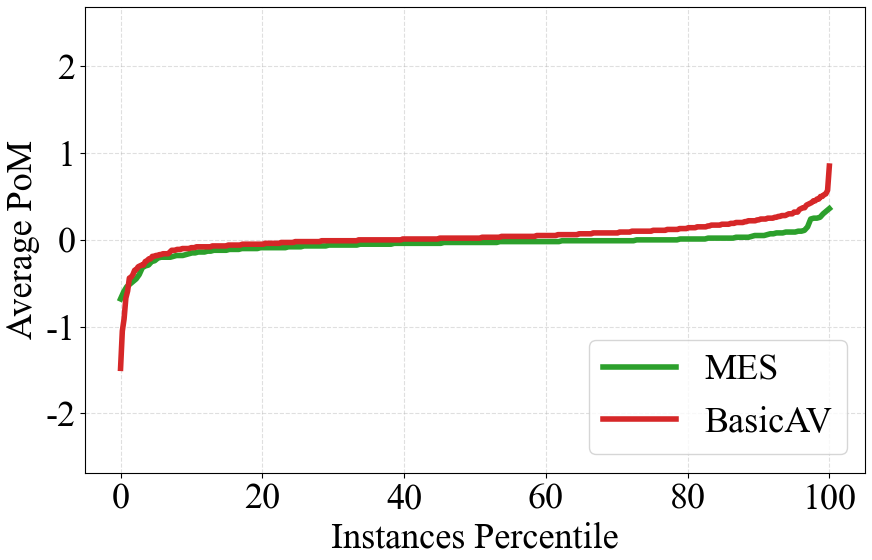}
        \caption{Average PoM for NW.}
    \end{subfigure}

    \par\medskip

    \begin{subfigure}{0.31\columnwidth}
        \centering
        \paperfigure{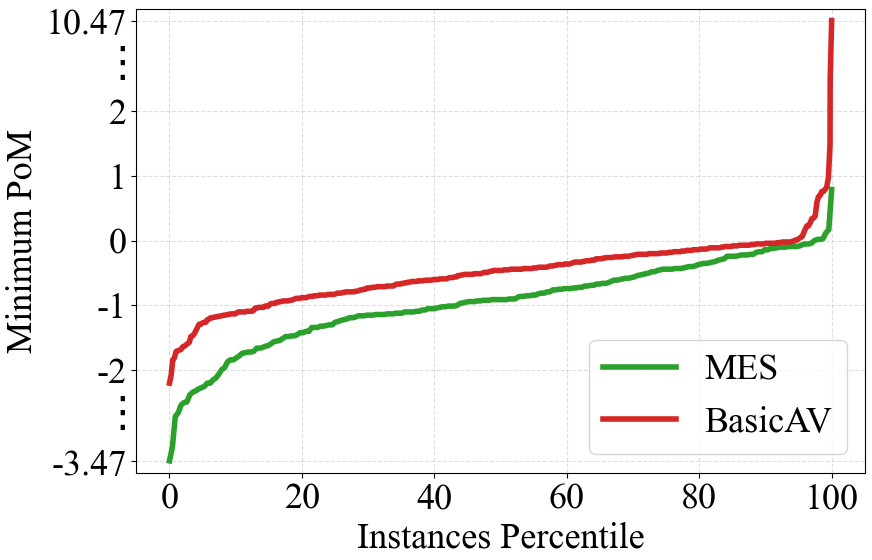}
        \caption{Minimum PoM for SW.}
    \end{subfigure}
    \hfill
    \begin{subfigure}{0.31\columnwidth}
        \centering
        \paperfigure{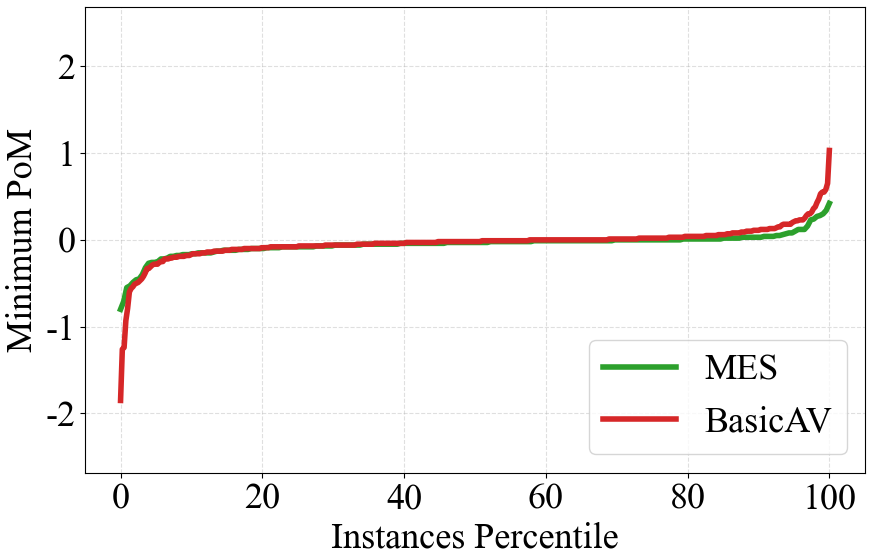}
        \caption{Minimum PoM for CC.}
    \end{subfigure}
    \hfill
    \begin{subfigure}{0.31\columnwidth}
        \centering
        \paperfigure{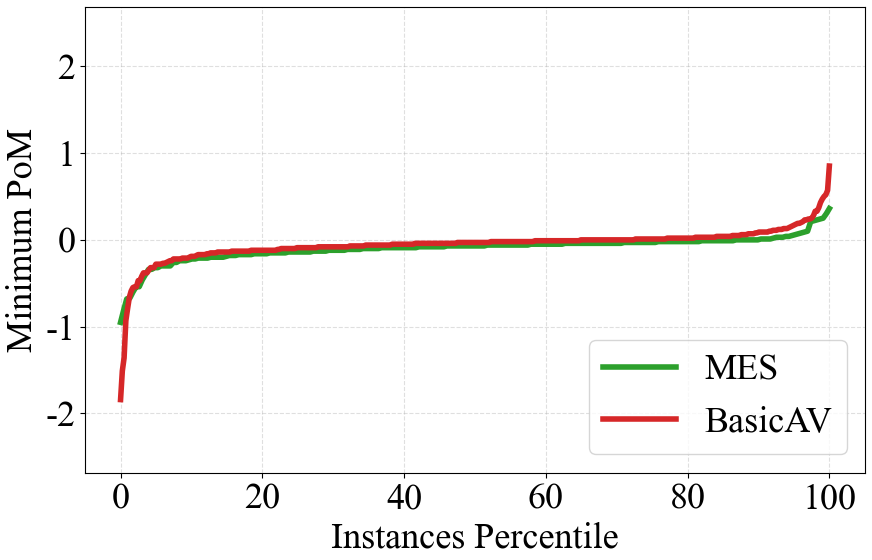}
        \caption{Minimum PoM for NW.}
    \end{subfigure}

    \caption{Price of Merging (Minimum and Average) 
    with respect to Social Welfare, CC-Score and Nash Welfare.}
    \label{fig:MinimumAveragePoM}
\end{figure}

The corresponding plots for the average and minimum PoM values show similar patterns. For example, \cref{fig:WelfareCCValues}(d) shows a similar trend for the average PoM values for SW as in Figure~\ref{fig:WelfareCCValues}(a). Again, we observe that the differences between \basicAV{} and \MesCost{} stem from a very small number of instances. The remaining figures are given in Figure~\ref{fig:MinimumAveragePoM}.

\paragraph{Equality Measures.}\label{sec:exp-equality}

Figure~\ref{fig:WelfareCCValues}(b) shows the maximum PoM values with respect to the CC-score, and Figure~\ref{fig:WelfareCCValues}(c) shows the same for Nash welfare.
In both cases, the upper tail is substantially larger for \basicAV{} than for \MesCost{}, suggesting that the strongest adverse effects of merging, both in terms of coverage and of Nash welfare, are more pronounced under \basicAV{}.
The corresponding results for average and minimum PoM values are reported in Figure~\ref{fig:MinimumAveragePoM}.

Our analysis demonstrates that the impact of project merging on both social welfare and voters' equality is far less detrimental under \MesCost{} than under \basicAV{}. Hence, while theoretically \MesCost{}~allows for very negative effects of coalition creation, we see that in practice choosing it over \basicAV{} is well-justified.

\FloatBarrier
\section{Conclusion}\label{sec:conclusion}

We initiated the study of strategic merging by project proposers in
participatory budgeting elections.  For several PB voting rules, we
showed that the independent coalitional election (ICE), where all
projects remain separate, is always stable.  For the two rules for
which ICE need not be stable, namely \basicAV{} and \MesCost{}, we
established that even checking stability is intractable.  Our
experiments on real-world data indicate that under \MesCost{} stability
is more common than under \basicAV{}, and that the adverse effects of
merging are less pronounced under \MesCost{}.

Our results provide many opportunities for further work. 
\begin{enumerate}
\item In the notion of stability we propose, we only take into account
  deviations by groups of proposers whose projects were not funded.
  It is plausible, however, that a successful proposer can choose to
  team up with an unsuccessful one, potentially asking for a partial
  transfer of utility.

\item Our computational complexity results are mostly negative.  It
  would be of high interest to mitigate this, for instance via
  parameterized algorithms.  A natural parameter to consider is, e.g.,
  the number of projects in the original~election.

\item We assumed that the proposers have full knowledge of the
  parameters of the game.  However, they might be uncertain, e.g.,
  about voters' exact preferences or about whether voters would be
  willing to support a merged project.  Taking this into account would
  be a compelling follow-up.

\item In our experimental investigation we restricted merging when
  projects do not have enough supporters in common.  More generally,
  one can expect that a voter might not be willing to support a merged
  project if only a small fraction of its cost comes from projects
  that the voter approves.  Incorporating such cost-sensitivity would
  provide an additional, arguably more realistic angle on strategic
  behavior by proposers.
  
  Alternatively, in our motivating example from Wieliczka we saw that
  voters supported projects that were close to them geographically,
  possibly without much concern for the exact content of the
  projects. Modeling such behavior would also be interesting.
\end{enumerate}

\section*{Acknowledgments}

This project has received funding from the European Research Council
(ERC) under the European Union's Horizon 2020 research and innovation
programme (grant agreement No.~101002854).

Grzegorz Lisowski was supported by the European Union under the
Horizon Europe project \href{https://perycles-project.eu/}
{\textcolor{black}{PERYCLES}} (Participatory Democracy that Scales).
Grzegorz Pierczy\'nski was supported by the National Science Centre,
Poland (grant No.~2022/45/N/ST6/00271).
Zein Pishbin was supported by the ERC Synergy Grant ADDI
(Advancing Digital Democratic Innovation,
\href{https://cordis.europa.eu/project/id/101166894}
{\textcolor{black}{doi.org/10.3030/101166894}}).

Funded by the European Union. Views and opinions expressed are however
those of the authors only and do not necessarily reflect those of the
European Union, the European Research Council, the European Research
Council Executive Agency, or the European Research Executive Agency.
Neither the European Union nor the granting authorities can be held
responsible for them.

\includegraphics[width=0.4\columnwidth]{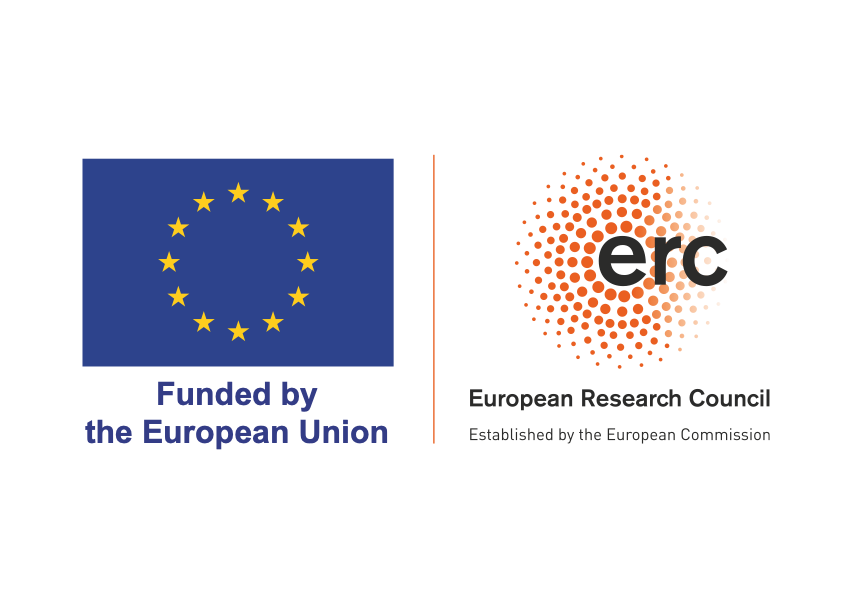}
~
\hspace{4em}
\raisebox{1.5cm}{\includegraphics[width=0.4\columnwidth]{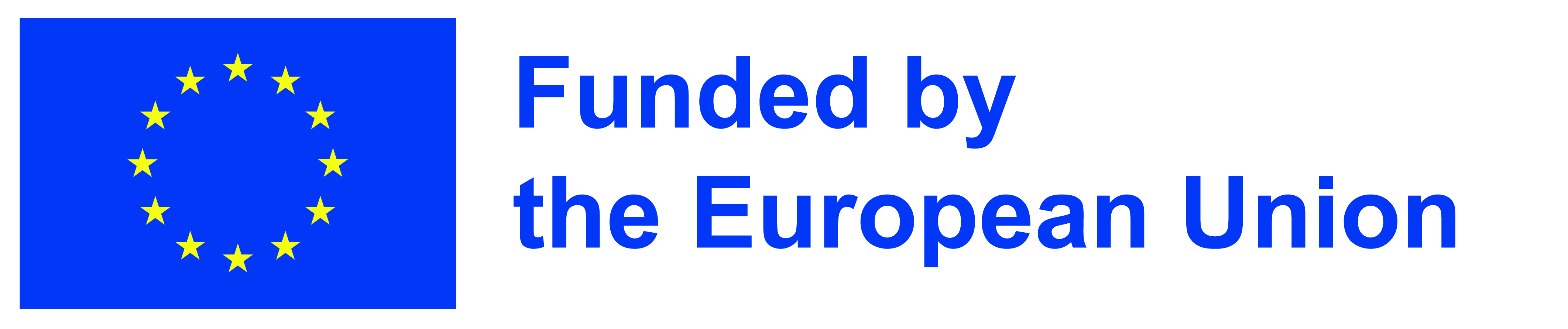}}

\FloatBarrier

\bibliography{biblio}


\end{document}